\documentclass[12pt]{article}
\usepackage[margin=1.25in]{geometry} 
\usepackage{amsmath,amsthm,amssymb,todonotes}
\usepackage{multirow}
\usepackage{times}
\usepackage{bm}
\usepackage{listings}
\usepackage{graphicx}
\usepackage{enumerate}
\usepackage[colorlinks,
linkcolor=blue,
anchorcolor=blue,
citecolor=blue
]{hyperref}
\usepackage{dsfont}
\usepackage{float}
\usepackage[title]{appendix}
\usepackage{booktabs}
\usepackage{caption}
\usepackage{tikz}
\usetikzlibrary{decorations.pathreplacing}
\usetikzlibrary{arrows,shapes}
\usetikzlibrary{arrows.meta,bending,positioning}
\usepackage{tikz}
\usepackage{graphicx}
\usepackage{subcaption}
\usepackage{chngcntr}
\usepackage{leftindex}

\hypersetup{colorlinks=true, urlcolor=blue}
\definecolor{highlight}{RGB}{190,30,45}

\usepackage[authoryear,round]{natbib}

\usepackage[title]{appendix}

\usepackage{bbm}

\usepackage{setspace}
\theoremstyle{plain}

\newtheorem{proposition}{Proposition}
\newtheorem{theorem}{Theorem}
\newtheorem{corollary}{Corollary}

\newtheorem{lemma}{Lemma}

\newtheorem{definition}{Definition}
\theoremstyle{remark}

\newcommand{\R}{\mathbb{R}}

\makeatletter

\newcommand{\Rmnum}[1]{\expandafter\@slowromancap\romannumeral #1@}

\title{A Theory of Grade Inflation\thanks{I am grateful to Jeffrey Ely, Piotr Dworczak, Andrew Ferdowsian, Yingni Guo, Maciej Kotowski, Xiao Lin, Alessandro Pavan, Kai Hao Yang, and Kun Zhang for helpful comments and suggestions.}}
\author{Yijun Liu\thanks{Department of Economics, University of Notre Dame.}}

\begin{document}
\maketitle



\begin{abstract}
    A university observes its students' abilities and discloses grades to an employer, who uses them to screen students in the labor market. This is a market segmentation problem in the sense of \citet*{bbm2015}, but with a monotone partition constraint: higher-ability students must receive weakly higher grades. Such a constraint typically arises from fairness considerations in grading. We show that when the university places greater weight on students' surplus than on the employer's surplus, the optimal grading rule exhibits grade inflation for a broad class of type distributions: a large fraction of students receive the highest few grades. This result does not require a concentration of high-ability students.
\end{abstract}



\newpage

\section{Introduction} \label{sec:intro}

In October 2025, \emph{The New York Times} reported that 60 percent of grades awarded at Harvard were A's, under the headline ``Harvard Students Skip Class and Still Get High Grades, Faculty Say.'' Grade inflation is not unique to Harvard. The \emph{Yale Daily News} reported that around 81 percent of grades awarded at Yale in the 2024--25 academic year were A's or A-minuses. Similarly, two-thirds of grades awarded in Princeton undergraduate coursework in 2024--25 were in the A range.\footnote{For Harvard, see
\href{https://www.nytimes.com/2025/10/06/us/harvard-students-absenteeism.html}{\emph{The New York Times}}.
For Yale, see
\href{https://yaledailynews.com/articles/a-a-share-was-higher-in-2024-25-than-in-2022-23-faculty-report-shows}{\emph{Yale Daily News}}.
For Princeton, see
\href{https://www.dailyprincetonian.com/article/2025/12/princeton-news-adpol-dean-michael-gordin-continued-grade-inflation-overuse-of-a-plus-faculty-meeting}{\emph{The Daily Princetonian}}.}
In fact, across American four-year colleges, the A was already the most common grade by the late 2000s, accounting for 43 percent of all letter grades.

 The trend has been ongoing for decades and has generated extensive discussion in both the media and academia about the causes and consequences of grade inflation, as well as whether institutions should cap the share of top grades. In this paper, we provide an explanation for  grade inflation---a large fraction of students receiving the highest few grades---as a natural consequence of the university's optimal information disclosure.

In our model, a student privately knows his ability, which also determines the output he produces if hired. An employer with all the bargaining power designs a hiring mechanism to screen the student.\footnote{The employer's market power is essential to our results. If employers instead competed for the student, he would be paid his expected ability conditional on his grade under any grading rule, then the university would be indifferent among all grading rules.} A university observes the student's ability and commits to a grading rule; the employer sees the grade before designing her hiring mechanism. Conditional on any grade, the employer faces the problem of a monopolist selling a single indivisible good to a buyer with a privately known valuation.


A grading rule is thus a market segmentation in the sense of \citet{bbm2015}. They consider the case in which arbitrary market segmentation is allowed. However, in many relevant applications, there is a natural monotone constraint on the segmentation. In particular, in the grading context, the university is typically constrained to assign weakly higher grades to higher-ability students---a fairness requirement that rules out, for instance, pooling the top and bottom of the ability distribution into A's while giving B's to the middle.

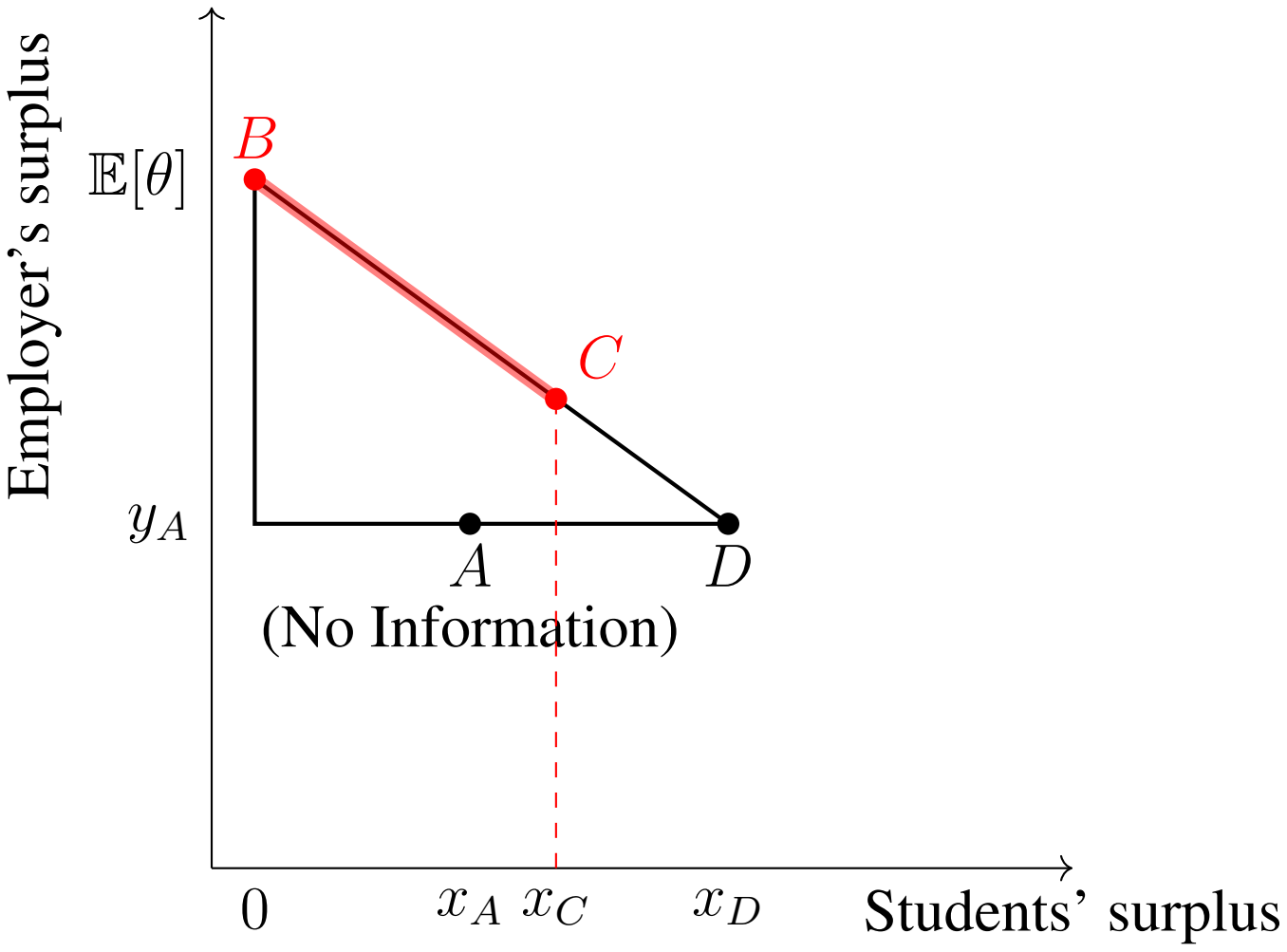
\begin{figure}[h]
	\centering
		\begin{tikzpicture}[x = 6cm, y = 6cm]
			
			\draw [->] (0, 0) -- (1, 0); 
			\draw [->] (0, 0) -- (0, 1);
                \node [below] at (1, 0) {Students' surplus}; 
                \node [left] at (-0.15, 0.7) {\rotatebox{90}{Employer's surplus}};

                \draw [thick] (0.05, 0.4) -- (0.05, 0.8) -- (0.6, 0.4) -- cycle;

                \node [left] at (0, 0.8) {$\mathbb E[\theta]$};
                \node [left] at (0, 0.4) {$y_A$};

                \node [below] at (0.05, 0) {$0$};
                \node [below] at (0.6, 0) {$x_D$};
                \node [below] at (0.3, 0) {$x_A$};
                \node [below] at (0.4, 0) {$x_{C}$};

                \filldraw[red] (0.4, 0.545) circle (2pt) node[anchor= south west]{$C$};
                \filldraw[black] (0.3, 0.4) circle (2pt) node[anchor= north]{$A$};
                \filldraw[red] (0.05, 0.8) circle (2pt) node[anchor= south]{$B$};
                \filldraw[black] (0.6, 0.4) circle (2pt) node[anchor= north]{$D$};
                \draw[ red, line width = 1 mm, opacity = 0.5] (0.05, 0.8) -- (0.4, 0.545);
                \node [below] at (0.3, 0.33) {(No Information)};

                \draw [red, dashed] (0.4, 0.) -- (0.4, 0.545);
		\end{tikzpicture}
        \caption{The Welfare Triangle from \citet*{bbm2015}}\label{fig:triangle}
\end{figure}

We model the university's payoff as a weighted sum of the student's and the employer's surplus, with weight $\lambda$ on the student and weight one on the employer. It is straightforward that the university's optimal grading rule must be efficient. Otherwise, the university could fully reveal the types of students who are unemployed under the current grading rule, which would strictly increase the employer's surplus while leaving the student's surplus unchanged, and hence strictly increase the university's payoff. Figure~\ref{fig:triangle} displays the welfare triangle of \citet{bbm2015}. They show that the entire Pareto frontier is attainable under unrestricted market segmentation. Under the monotone-partition constraint, however, when the no-information outcome is inefficient, the set of attainable efficient welfare outcomes shrinks to a strict subset of the Pareto frontier, represented by the line segment $BC$. The reason is that any informative monotone partition strictly increases the employer's surplus relative to the no-information outcome. We discuss the location of point $C$ in detail in Section~\ref{sec:triangle}.

When the university places greater weight on the employer's surplus, $\lambda<1$, its optimal outcome is point $B$ in Figure~\ref{fig:triangle}, which can be implemented by fully revealing type information. When the university places greater weight on the student's surplus, $\lambda>1$, its optimal outcome is instead point $C$. We show that, for a broad class of type distributions, the grading rule that implements this outcome exhibits grade inflation: a large fraction of students receive the highest few grades.

To see this, consider the example with types uniformly distributed on $[0,1]$. Because the employer's problem is equivalent to that of a monopolist selling an indivisible good, her optimal hiring policy is characterized by a cutoff: she hires all types above the cutoff and keeps an amount of output equal to the cutoff from every hired type. Without grade information, the employer hires only students with type above $1/2$. Now suppose the university partitions the type space at $1/2$ and assigns an A to types in $[1/2,1]$. These students are hired on the same terms as under no information. The employer can then screen the remaining students separately and hires those with type in $[1/4,1/2]$, who would otherwise have been unemployed. Assign these students a B, and repeat the same construction by partitioning successively at $1/8$, $1/16$, and so on. Under this grading rule, every student is eventually hired. Lower types who would have been unemployed without grades are instead hired at progressively lower cutoffs and are therefore strictly better off, while the previously employed students are unaffected. Under this grading rule,  50 percent of students receive an A, and 75 percent receive either an A or a B.

We call the rule that recursively partitions at the employer's optimal hiring cutoff for the remaining population the \emph{recursive grading rule}. Theorem~\ref{thm:recursiveoptimality} shows that, whenever the type density is log-concave, this rule is exactly optimal for a university that places greater weight on students' surplus, $\lambda>1$. This class includes the uniform, normal, and exponential distributions (including their truncated versions), as well as Beta distributions with both shape parameters at least one. We establish a lower bound on the employer's surplus among efficient grading rules under log-concavity and show that the recursive grading rule attains it. Intuitively, the recursive grading rule provides just enough information to secure employment for every student, but not so much that the employer can extract additional surplus from them.

Under this optimal grading rule, higher grades cover wider ranges of types and are received by more students (Proposition~\ref{prop:gradeorder}). Moreover, grades are concentrated at the top: at least $1-(1-e^{-1})^{m}$ of students receive one of the highest $m$ grades (Theorem~\ref{thm:inflationlogconcave}). In particular, at least $36.8$ percent of students receive the highest grade, and at least $60$ percent receive one of the highest two grades. Importantly, none of these results require high types to be common. A log-concave density may be decreasing, so that most students have low types, yet a large fraction still receive the highest few grades. Thus, top-heavy grades need not reflect a top-heavy type distribution.

To understand this result, note that when the employer chooses the hiring cutoff, she faces a trade-off between the fraction of types she hires and the amount of output she retains from each hired type. Log-concavity implies an increasing hazard rate, which in turn means that raising the hiring cutoff excludes an increasingly large fraction of the population. The employer therefore cannot optimally restrict employment to an arbitrarily small upper tail of any truncated population. In fact, at least a fraction $1/e$ is hired even without further distinctions within that population.  It follows that each grade must contain at least a fraction $1/e$ of the remaining population, generating concentration in the highest few grades.

Outside the log-concave class, the recursive grading rule may not be optimal. However, the grade inflation result extends to the broader class of distributions with an increasing hazard rate (Theorem~\ref{thm:increasinghazardrate}). When the recursive grading rule is not optimal, we show that the highest two grades together must include every student who would be hired without any grade information. Otherwise, the university could merge these two grades into one while preserving efficiency and strictly increasing students' surplus. It follows that each successive pair of grades must contain at least a fraction $1/e$ of the remaining population. Hence, at least $1-(1-e^{-1})^m$
of students receive one of the highest $2m$ grades. In particular, at least $36.8$ percent receive one of the highest two grades, and at least $60$ percent receive one of the highest four.

\begin{figure}[htbp]
    \centering
    \begin{tikzpicture}[line width=0.7pt, align=center]
        \draw (0.2,0) rectangle (9.8,4.5);
        \node at (5,3.92) {Increasing hazard rate};

        \draw (3.55,1.95) ellipse [x radius=2.55, y radius=1.38];
        \draw (6.45,1.95) ellipse [x radius=2.55, y radius=1.38];

        \node at (2.54,1.95) {Increasing\\density};
        \node at (7.5,1.95) {Log-concave\\density};
    \end{tikzpicture}
    \caption{Relationship among the Three Distributional Conditions}
    \label{fig:hazard}
\end{figure}
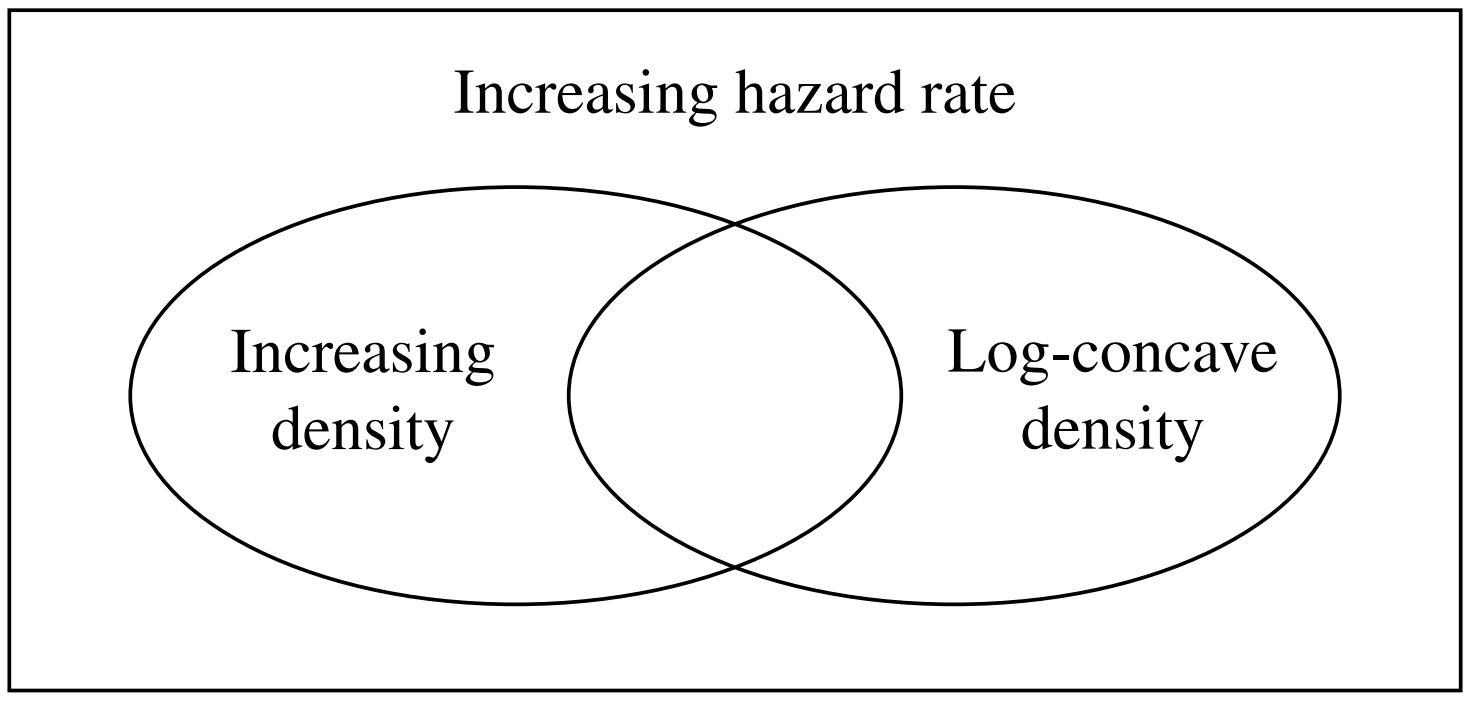

If we further restrict attention to the increasing-density class, a subset of the increasing-hazard-rate class (Figure~\ref{fig:hazard} shows how the three classes are related), the lower bound on the fraction of students hired without grade information rises from $1/e$ to $1/2$. Therefore, each pair of grades must contain at least a fraction $1/2$ of the remaining population. Theorem~\ref{thm:increasingdensity} then implies that at least $1-\left(\frac{1}{2}\right)^m$
of students receive one of the highest $2m$ grades. In particular, at least $50$ percent receive one of the highest two grades, and at least $75$ percent receive one of the highest four grades.

We therefore provide a theoretical explanation for grade inflation based on the university's optimal information disclosure. For a broad class of type distributions, the employer optimally hires a substantial fraction of students even without grade information. The university therefore cannot make finer distinctions among high types without reducing their surplus, and the resulting gains to lower types are insufficient to offset these losses. Finer distinctions among lower types, by contrast, can help them obtain employment and increase their surplus. As a result, the optimal grading rule features grade inflation: a large fraction of students receive the highest few grades.

The rest of the paper is organized as follows. Section~\ref{sec:literature} reviews the related literature. Section~\ref{sec:model} presents the model, and Section~\ref{sec:hiringpolicy} characterizes the employer's hiring policy. Section~\ref{sec:welfare} characterizes the welfare outcomes attainable under monotone grading and identifies the university's preferred outcome. Section~\ref{sec:recursive} studies the recursive grading rule and establishes grade-inflation results under log-concavity, while Section~\ref{sec:generalinflation} extends these results to distributions with an increasing density or an increasing hazard rate. Section~\ref{sec:conlusion} concludes. All proofs are provided in the Appendix.

\subsection{Related Literature} \label{sec:literature}


Our model builds on the literature on price discrimination and market segmentation. The classical literature takes a segmentation as given and studies how it affects output, prices, and welfare \citep{schmalensee1981, Varian1985, nahata1990, Aguirre2010, cowan2016}. Our paper is particularly related to \citet{bbm2015}, who instead characterize what can be achieved across all market segmentations and show that every point in the surplus triangle is attainable. Subsequent work includes \citet{yang2022}, who studies segmentation chosen by a data broker that sells consumer data to a seller, and \citet{haghpanah2022limits}, who consider the welfare implications of segmentation when the seller can offer a menu of multiple products. Relative to \citet{bbm2015}, we impose a monotone partition constraint and characterize the resulting welfare Pareto frontier and optimal grading rule.

This paper is also related to the literature on consumer disclosure with evidence. \citet{glode2018voluntary} consider an informed agent who commits, before learning his type, to a plan of ex post verifiable signals and then faces a monopolist. \citet{Ali2022} study a consumer who holds hard evidence about her type and voluntarily discloses an interval containing it to a seller. Our recursive grading rule coincides with their greedy segmentation, which arises in the consumer-optimal equilibrium for power distributions.\footnote{Section~\ref{sec:discussionpower} discusses this connection in detail.} We extend this result to log-concave distributions and also characterize the implications when recursive grading is not optimal. \citet{ali2026design} show that evidence disclosure and information design can generate approximately equivalent outcomes in related settings, and our paper can be viewed as an instance of this broader connection.

Our paper is also related to Bayesian persuasion \citep{Kamenica2011} and, within that literature, to work on monotone signals. Monotone partitions are optimal in some persuasion problems in which payoffs depend on the posterior mean \citep{dworczak2019simple}. A separate strand of the literature imposes monotonicity as a constraint on the sender \citep{GOLDSTEIN201834, kolotilin2019, Ivanov2021, MENSCH2021521, Onuchic2023, Kolotilin2024}. In these papers, the receiver chooses an action based on her posterior belief. In our setting, by contrast, the receiver is a principal who responds to each signal by designing a screening mechanism.

Several papers offer alternative explanations for grade inflation. In \citet{chan2007signaling}, the labor market cannot distinguish a school with high-ability students from one with lenient grading, giving each school an incentive to inflate grades. \citet{ostrovsky2010information} study information disclosure in matching markets and show that transcripts are coarse because a school can place its students better on average when employers know less about each individual student. In \citet{boleslavsky2015grading}, schools competing to place their graduates choose uninformative grading, which shifts evaluators' attention toward school quality and strengthens schools' incentives to invest in it. In these papers, less informative grades benefit weaker students by allowing them to pool with stronger students. Our result works the other way: coarse grades at the top benefit the strongest students by protecting their rents from an employer with market power.


Finally, a related literature studies the design of grading rules and certification schemes. One strand examines how grading can motivate effort \citep{DUBEY201072, Zubrickas2015, Rodina2020, Zapechelnyuk2020}. \citet{Onuchic2023} apply their framework to a school that chooses grades to maximize tuition revenue when students' labor-market payoffs depend on both ability and effort. Another strand explains why certification may be coarse. In \citet{Harbaugh2018}, coarse grades encourage applicants of intermediate quality to seek certification. We abstract from both effort and participation: ability is exogenous, and grading is mandatory. In our model, coarseness arises solely from how the employer uses the information contained in grades.

\section{Model} \label{sec:model}

There are three players: an agent (he), interpreted as a student; a principal (she), interpreted as an employer; and a university. The agent seeks employment from the principal and privately observes his ability, represented by a type $\theta\in\Theta\equiv[\underline{\theta},\bar{\theta}]$, where $0\leq\underline{\theta}<\bar{\theta}\leq\infty$. The type $\theta$ is drawn from a distribution $F$ with density $f$, where $f(\theta)>0$ for all $\theta\in(\underline{\theta},\bar{\theta})$. The university observes the agent's type and discloses information about it to the principal through a grading rule.

\textbf{Grading rules.} The university commits to a deterministic grading rule $\pi:\Theta\to\mathcal{S}$, where $\mathcal{S}$ is the set of grades. We restrict attention to monotone partition grading rules: for every grade $s\in\mathcal{S}$, the set of types receiving that grade, $I_s:=\{\theta\in\Theta:\pi(\theta)=s\},$ is an interval, possibly degenerate. Thus, whenever two types receive the same grade, all intermediate types receive that grade as well.



A nondegenerate interval pools the types it contains, whereas a singleton grade fully reveals the agent's type. For example, a grading rule may take the form of a letter-grade system that pools types into intervals corresponding to grades such as A, B, C, D, and F, or it may fully reveal students' types by assigning their exact scores as grades. We impose no upper bound on the number of grades. In particular, both no information, under which all types receive the same grade, and full revelation, under which every type receives a distinct grade, are admissible.


\textbf{Hiring policies.} If hired, an agent of type $\theta$ produces output $\theta$. The principal has commitment power and, after observing grade $s$, offers a direct hiring mechanism
\[
(q_s,t_s),
\qquad
q_s:I_s\to[0,1],
\qquad
t_s:I_s\to\mathbb{R}.
\]
If the agent reports $\hat{\theta}\in I_s$, he is hired with probability $q_s(\hat{\theta})$. Conditional on being hired, the principal retains $t_s(\hat{\theta})$ units of output, while the agent receives the residual $\theta-t_s(\hat{\theta})$. If the agent is not hired, both players receive zero.

Under truthful reporting, the agent's and principal's expected payoffs conditional on type $\theta$ and grade $s$ are, respectively,
\[
U_a^s(\theta)
=
q_s(\theta)\bigl(\theta-t_s(\theta)\bigr),
\qquad
U_p^s(\theta)
=
q_s(\theta)t_s(\theta).
\]
The principal chooses the hiring policy to maximize her expected payoff.

\textbf{The university's objective.} For a grading rule $\pi$, let
\[
U_a(\pi)
=
\int_{\Theta}
U_a^{\pi(\theta)}(\theta)\,dF(\theta),
\qquad
U_p(\pi)
=
\int_{\Theta}
U_p^{\pi(\theta)}(\theta)\,dF(\theta)
\]
denote the agent's and principal's ex ante surpluses under the principal's optimal hiring policies. The university values both the agent's and the principal's surplus, and its objective is represented by
\[
V(\pi)
=
\lambda U_a(\pi)+U_p(\pi),
\qquad
\lambda\in[0,\infty).
\]
The parameter $\lambda$ measures the weight the university places on the agent's surplus relative to the principal's. The university chooses a monotone partition grading rule to maximize $V(\pi)$.

\section{The Hiring Policy} \label{sec:hiringpolicy}

We first characterize the principal's optimal hiring policy following a given grade. Because the grade is publicly observed, the agent can report only types that are consistent with that grade.

\begin{definition}
    A hiring policy \((q_s,t_s)\) is implementable if it satisfies incentive compatibility and individual rationality,
\[
q_s(\theta)\bigl(\theta-t_s(\theta)\bigr)
\geq
q_s(\hat{\theta})
\bigl(\theta-t_s(\hat{\theta})\bigr)
\qquad
\text{for all }\theta,\hat{\theta}\in I_s,
\tag{IC}
\]
\[
q_s(\theta)\bigl(\theta-t_s(\theta)\bigr)\geq0
\qquad
\text{for all }\theta\in I_s.
\tag{IR}
\]
\end{definition}

Given a nondegenerate grade \(s\), the principal solves
\[
\max_{q_s,t_s}
\int_{I_s}
q_s(\theta)t_s(\theta)\,dF(\theta\mid s)
\qquad
\text{subject to \((IC)\) and \((IR)\).}
\]
The principal's problem is equivalent to that of a monopolist selling a single indivisible good to a risk-neutral buyer with a privately known valuation. A classical result of \citet{riley1983optimal} establishes that the optimal selling mechanism is a take-it-or-leave-it price offer. In our setting, this translates into a deterministic hiring cutoff, with the principal retaining the same amount of output from every hired type. The following lemma states this result in our notation.



\begin{lemma}
\label{lem:optimalcutoff}
For any grade $s$ that pools types in a nondegenerate interval $[a,b]$, let
$
t_{[a,b]}
\in
\arg\max_{t\in[a,b]}
t\bigl(1-F(t\mid s)\bigr).
$
Then the principal's optimal hiring policy following grade $s$ is
\[
q_s(\theta)
=
\begin{cases}
1, & \theta\geq t_{[a,b]},\\
0, & \theta<t_{[a,b]},
\end{cases}
\qquad
t_s(\theta)=t_{[a,b]}.
\]
\end{lemma}

Therefore, the principal's optimal hiring policy is characterized by a cutoff: she hires all types above the cutoff and retains output equal to the cutoff from every hired type. For a grade $s$ that pools types in $[a,b]$, the probability of hiring under cutoff $t$ is
$
1-F(t\mid s)
=
\frac{F(b)-F(t)}{F(b)-F(a)}.
$
Hence, the optimal cutoff following grade $s$ is
\begin{equation}
\label{eq:optimalcutoff}
t_{[a,b]}
:=
\arg\max_{t\in[a,b]}
t\bigl(F(b)-F(t)\bigr).
\end{equation}
Because the objective in \eqref{eq:optimalcutoff} is continuous, an optimal cutoff exists.\footnote{When multiple cutoffs maximize the principal's payoff, we assume that she chooses the lowest one, which is the agent's preferred cutoff. When the agent is indifferent between employment and his outside option, we assume that he accepts employment.}

\section{Welfare and Efficient Grading} \label{sec:welfare}


\subsection{Welfare benchmarks and the surplus triangle} \label{sec:triangle}

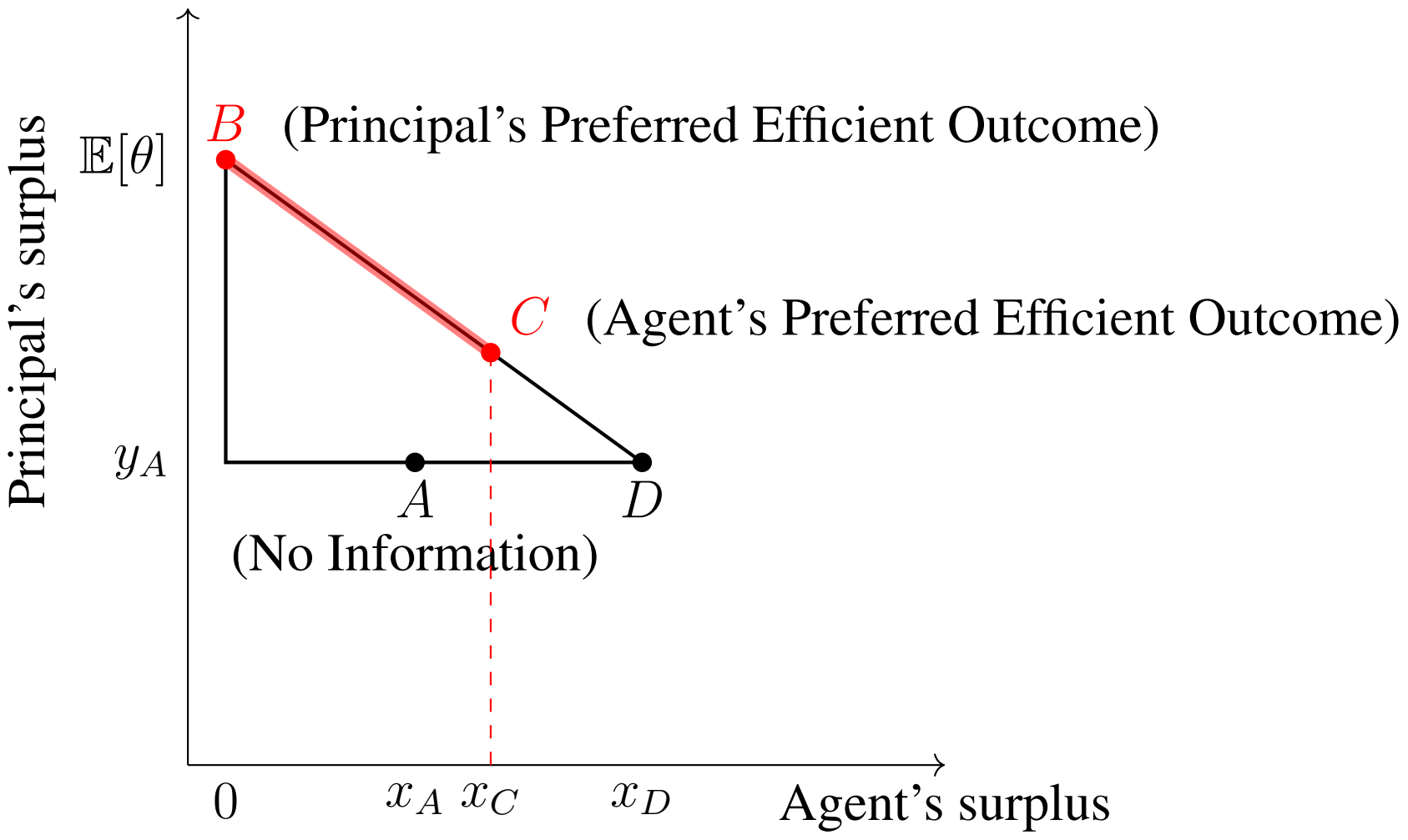
\begin{figure}[h]
	\centering
		\begin{tikzpicture}[x = 6cm, y = 6cm]
			
			\draw [->] (0, 0) -- (1, 0); 
			\draw [->] (0, 0) -- (0, 1);
                \node [below] at (1, 0) {Agent's surplus}; 
                \node [left] at (-0.15, 0.6) {\rotatebox{90}{Principal's surplus}};

                \draw [thick] (0.05, 0.4) -- (0.05, 0.8) -- (0.6, 0.4) -- cycle;

                \node [left] at (0, 0.8) {$\mathbb E[\theta]$};
                \node [left] at (0, 0.4) {$y_A$};

                \node [below] at (0.05, 0) {$0$};
                \node [below] at (0.6, 0) {$x_D$};
                \node [below] at (0.3, 0) {$x_A$};
                \node [below] at (0.4, 0) {$x_{C}$};

                \filldraw[red] (0.4, 0.545) circle (2pt) node[anchor= south west]{$C$};
                \filldraw[black] (0.3, 0.4) circle (2pt) node[anchor= north]{$A$};
                \filldraw[red] (0.05, 0.8) circle (2pt) node[anchor= south]{$B$};
                \filldraw[black] (0.6, 0.4) circle (2pt) node[anchor= north]{$D$};
                \draw[ red, line width = 1 mm, opacity = 0.5] (0.05, 0.8) -- (0.4, 0.545);
                \node [right] at (0.5, 0.585) {(Agent's Preferred Efficient Outcome)};
                \node [right] at (0.1, 0.84) {(Principal's Preferred Efficient Outcome)};
                \node [below] at (0.3, 0.33) {(No Information)};

                \draw [red, dashed] (0.4, 0.) -- (0.4, 0.545);
		\end{tikzpicture}
        \caption{The Welfare Pareto Frontier}\label{fig:paretofrontier}
\end{figure}

Figure~\ref{fig:paretofrontier} depicts the surplus triangle of \citet{bbm2015}. The horizontal axis represents the agent's surplus, which is bounded below by zero. The vertical axis represents the principal's surplus, which is bounded below by her no-information surplus. Finally, the sum of the two surpluses cannot exceed the expected total output, $\mathbb{E}[\theta]$. \citet{bbm2015} show that every point in this triangle is attainable under unrestricted market segmentation.

Under monotone partition grading rules, we first show in Proposition~\ref{prop:efficiency} that the university's optimal grading rule must be efficient, so the resulting welfare outcome lies on the Pareto frontier of the triangle. We then show that, in the nontrivial case where the no-information outcome is inefficient, the set of feasible efficient welfare outcomes under monotone partition grading rules is the line segment $BC$ in Figure~\ref{fig:paretofrontier}, where $C$ is an interior point on the hypotenuse.

\begin{proposition}\label{prop:efficiency}
    The university's optimal grading rule is efficient. 
\end{proposition}

This result is straightforward. Suppose a grade pools types in $[a,b]$, and the principal chooses a cutoff $t>a$. Consider fully revealing the types in $[a,t)$ while leaving all other grades unchanged. The principal's optimal cutoff for types in $[t,b]$ remains $t$.\footnote{Since $t$ solves
$
\max_{z\in[a,b]} z\bigl(F(b)-F(z)\bigr),
$
it also solves
$
\max_{z\in[t,b]} z\bigl(F(b)-F(z)\bigr).
$}
The agent's surplus is unchanged: types that were previously employed remain employed on the same terms, while types in $[a,t)$, who were previously unemployed, are now hired under full revelation, so their surplus remains zero. The principal's surplus, however, strictly increases. Thus, from any inefficient grading rule, we can construct an efficient grading rule that preserves the agent's surplus and strictly increases the principal's surplus, thereby strictly increasing the university's objective.




To characterize the feasible efficient welfare outcomes under monotone partitions, we first define several benchmark points in the surplus triangle. Let $A$ denote the no-information outcome, where the principal uses only the prior.  Let $B$, the upper-left vertex, denote the principal-optimal outcome, attained under full revelation. Let $C$ denote the efficient outcome that maximizes the agent's surplus among all monotone partition grading rules. Finally, let $D$, the lower-right vertex, denote the agent-optimal outcome under unrestricted segmentation. The following proposition characterizes the feasible efficient welfare outcomes under monotone partition grading rules.




\begin{proposition} \label{prop:feasibleset}
      The set of feasible efficient welfare outcomes under monotone partition grading rules is the line segment $BC$ in Figure~\ref{fig:paretofrontier}. Moreover, if $x_A = x_D$, then $x_C = x_A = x_D$; if $x_A \neq x_D$, then $x_A < x_C < x_D$.
\end{proposition}

Let us refer to point $B$ as the \emph{Principal's Preferred Efficient Outcome} and point $C$ as the \emph{Agent's Preferred Efficient Outcome}. It is straightforward that point $B$ can be attained by a monotone partition grading rule. The nontrivial part of Proposition~\ref{prop:feasibleset} is to characterize the position of point $C$ relative to points $A$ and $D$, and to show that every point on the line segment connecting $B$ and $C$ can be attained by a monotone partition grading rule.

When the no-information outcome is already efficient, i.e., $A=D$, the agent's preferred efficient outcome also coincides with it, so $C=A=D$. In this case, point $C$ is attained by pooling all types into a single grade.

When the no-information outcome is inefficient, i.e., $A\neq D$, we have $x_A<x_C<x_D$. To see the first inequality, $x_A<x_C$, let $t_0$ denote the principal's optimal cutoff under no information. Relative to the no-information outcome, the university can separate types below and above $t_0$ into two grades. This leaves the surplus of types above $t_0$ unchanged while increasing the surplus of types below $t_0$.\footnote{The grading rule can be made efficient by further revealing any types below $t_0$ that remain unemployed under this two-grade partition.} Therefore, the agent's preferred efficient outcome must give the agent strictly greater surplus than the no-information outcome, implying $x_C>x_A$.

On the other hand, the monotone-partition restriction prevents the university from attaining the agent-optimal outcome under unrestricted segmentation, so $C\neq D$ and hence $x_C<x_D$. The key is that any informative monotone partition must reveal at least one nontrivial threshold separating lower and higher types, and this strictly raises the principal's surplus above her no-information surplus.\footnote{Because the no-information outcome is inefficient, attaining outcome $C$ requires an informative grading rule.} To see this, let $t$ be such a threshold and let $t_0$ denote the principal's optimal cutoff under no information. If $t<t_0$, the principal can preserve her no-information surplus by continuing to hire all types above $t_0$, while also extracting positive surplus from employing some types below $t$. If $t>t_0$, the principal can gain additional surplus from employing types above $t$ while continuing to hire all types above $t_0$.\footnote{The principal can achieve this by setting a cutoff of $t$ for types above $t$ and a cutoff of $t_0$ for types below $t$.} Thus, any informative monotone partition strictly increases the principal's surplus relative to the no-information outcome, implying $x_C<x_D$.

Monotone grading can therefore eliminate the employment distortion and improve both parties' surplus relative to no information, but it cannot allocate all of the resulting efficiency gains to the agent. The Pareto frontier consequently contracts from $BD$ to $BC$.

Next, we show that every point on the line segment connecting $B$ and $C$ can be attained by a monotone partition grading rule. Starting from a grading rule that implements outcome $C$, the university can progressively reveal types from the top of the distribution, thereby transferring an arbitrary amount of surplus from the agent to the principal while preserving efficiency.

To see this, start from the highest nondegenerate interval grade $[a,b]$. The university can perfectly reveal types in $[\mu, b]$ for any $\mu \in [a,b]$. These revealed types continue to be hired, but the principal now retains their entire output. Importantly, this modification leaves the surplus of all remaining types unchanged. Types assigned to other grades are unaffected, and for types in $[a,\mu]$, the principal continues to choose cutoff $a$,  since removing high types does not make a higher cutoff more attractive within an efficient pool. Formally, for any $t\in[a,\mu]$,
\[
\begin{aligned}
&a\bigl(F(\mu)-F(a)\bigr)
-t\bigl(F(\mu)-F(t)\bigr)\\
&\quad=
a\bigl(F(b)-F(a)\bigr)
-t\bigl(F(b)-F(t)\bigr)
+(t-a)\bigl(F(b)-F(\mu)\bigr)
\geq 0.
\end{aligned}
\]
The difference between the first two terms is nonnegative because the original pool is efficient, and the final term is also nonnegative. Thus, the university can transfer  an arbitrary amount of the agent's surplus for types in $[a,b]$ to the principal while preserving efficiency. Once the highest grade is fully revealed, the same procedure can be applied recursively to lower grades. Hence, every intermediate point on the line segment connecting $BC$ can be attained by a monotone partition grading rule.

\subsection{The university's preferred welfare outcome} \label{sec:preferredoutcome}


The university's objective is a weighted sum of the agent's and principal's surpluses, with weight $\lambda$ on the agent's surplus and weight $1$ on the principal's. Therefore, the university's preferred welfare outcome depends on the magnitude of $\lambda$, which determines the slope of its indifference curve.

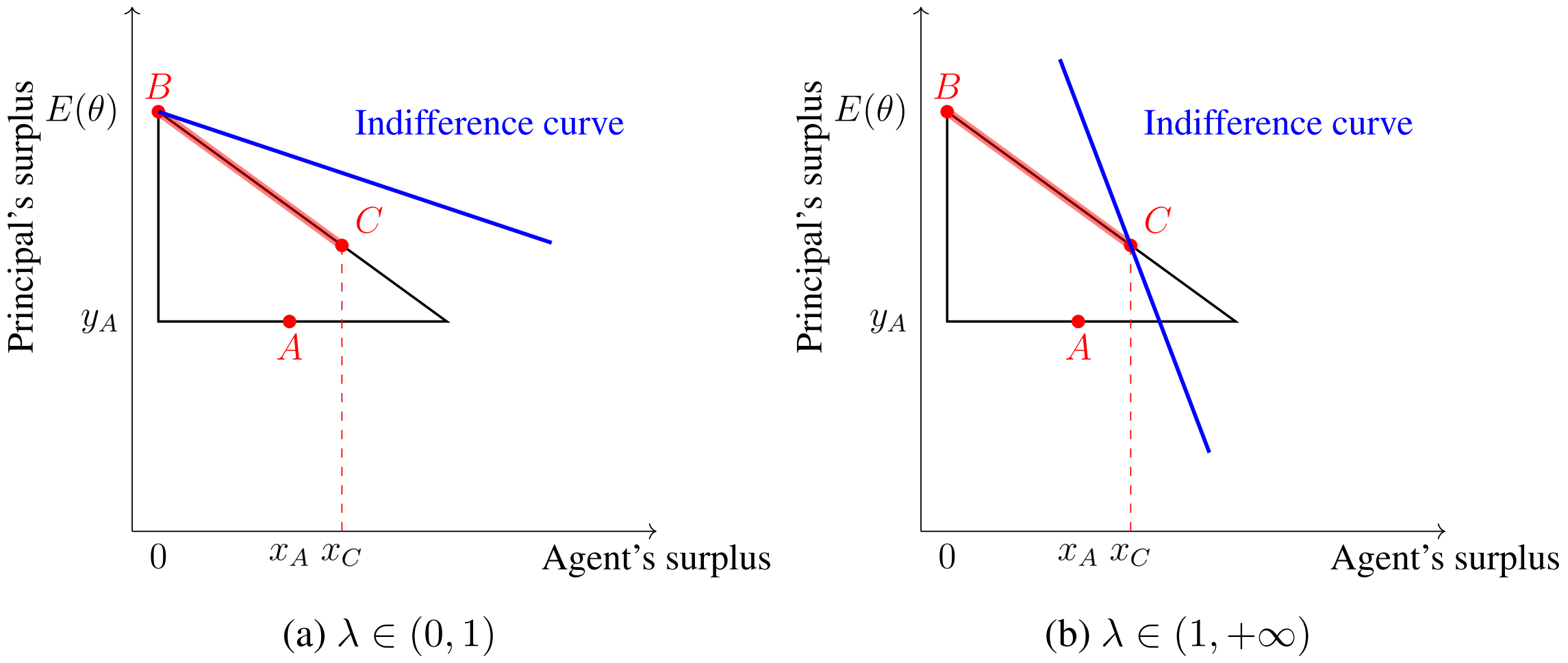
\begin{figure}[htbp]
    \centering

    \begin{subfigure}[t]{0.5\textwidth}
        \centering
        \resizebox{\linewidth}{!}{%
            \begin{tikzpicture}[x=6cm, y=6cm]

                \draw[->] (0,0) -- (1,0);
                \draw[->] (0,0) -- (0,1);
                \node[below] at (1,0) {Agent's surplus};
                \node[left] at (-0.15,0.6)
                    {\rotatebox{90}{Principal's surplus}};

                \draw[thick]
                    (0.05,0.4) -- (0.05,0.8) -- (0.6,0.4) -- cycle;

                \node[left] at (0,0.8) {$E(\theta)$};
                \node[left] at (0,0.4) {$y_A$};

                \node[below] at (0.05,0) {$0$};
                \node[below] at (0.3,0) {$x_A$};
                \node[below] at (0.4,0) {$x_C$};

                \filldraw[red] (0.4,0.545) circle (2pt)
                    node[anchor=south west] {$C$};
                \filldraw[red] (0.3,0.4) circle (2pt)
                    node[anchor=north] {$A$};
                \filldraw[red] (0.05,0.8) circle (2pt)
                    node[anchor=south] {$B$};

                \draw[red, line width=1mm, opacity=0.5]
                    (0.05,0.8) -- (0.4,0.545);
                \draw[red, dashed]
                    (0.4,0) -- (0.4,0.545);

                \draw[blue, line width=0.45mm]
                    (0.05,0.8) -- (0.8,0.55);
                \node[blue, right] at (0.4,0.78)
                    {Indifference curve};

            \end{tikzpicture}%
        }
        \caption{$\lambda \in (0,1)$}
        \label{fig:ic1}
    \end{subfigure}\hfill
    \begin{subfigure}[t]{0.5\textwidth}
        \centering
        \resizebox{\linewidth}{!}{%
            \begin{tikzpicture}[x=6cm, y=6cm]

                \draw[->] (0,0) -- (1,0);
                \draw[->] (0,0) -- (0,1);
                \node[below] at (1,0) {Agent's surplus};
                \node[left] at (-0.15,0.6)
                    {\rotatebox{90}{Principal's surplus}};

                \draw[thick]
                    (0.05,0.4) -- (0.05,0.8) -- (0.6,0.4) -- cycle;

                \node[left] at (0,0.8) {$E(\theta)$};
                \node[left] at (0,0.4) {$y_A$};

                \node[below] at (0.05,0) {$0$};
                \node[below] at (0.3,0) {$x_A$};
                \node[below] at (0.4,0) {$x_C$};

                \filldraw[red] (0.4,0.545) circle (2pt)
                    node[anchor=south west] {$C$};
                \filldraw[red] (0.3,0.4) circle (2pt)
                    node[anchor=north] {$A$};
                \filldraw[red] (0.05,0.8) circle (2pt)
                    node[anchor=south] {$B$};

                \draw[red, line width=1mm, opacity=0.5]
                    (0.05,0.8) -- (0.4,0.545);
                \draw[red, dashed]
                    (0.4,0) -- (0.4,0.545);

                \draw[blue, line width=0.45mm]
                    (0.265,0.9) -- (0.55,0.15);
                \node[blue, right] at (0.4,0.78)
                    {Indifference curve};

            \end{tikzpicture}%
        }
        \caption{$\lambda \in (1,+\infty)$}
        \label{fig:ic2}
    \end{subfigure}

    \caption{The University's Preferred Welfare Outcome}
    \label{fig:optimaloutcome}
\end{figure}

As illustrated in Figure~\ref{fig:optimaloutcome}, when $\lambda\in(0,1)$, the university places greater weight on the principal's surplus, so its indifference curve is flatter than the hypotenuse of the surplus triangle. Its preferred welfare outcome is therefore point $B$, the \emph{Principal's Preferred Efficient Outcome}. When $\lambda\in(1,\infty)$, the university places greater weight on the agent's surplus, so its indifference curve is steeper than the hypotenuse. Its preferred welfare outcome is therefore point $C$, the \emph{Agent's Preferred Efficient Outcome}. When $\lambda=1$, the university weights the two parties' surpluses equally, and every point on $BC$ is optimal.

\begin{corollary}
  The university's preferred welfare outcome is point \(B\) if \(0\leq\lambda<1\), point \(C\) if \(\lambda>1\), and any point on the line segment  \(BC\) if \(\lambda=1\).
\end{corollary}


The grading rule that implements outcome $B$ is simply full revelation, whereas the grading rule that implements outcome $C$ is nontrivial. In the following sections, we focus on the case in which the university places greater weight on the student's welfare than on the principal's welfare, i.e., $\lambda>1$. We refer to the grading rule that implements the agent's preferred efficient outcome $C$ as the \emph{optimal grading rule}.

In Section~\ref{sec:recursive}, we show that under log-concave distributions, the optimal grading rule has a simple recursive structure and assigns more students to higher grades than to lower grades. In Section~\ref{sec:generalinflation}, we show that the grade inflation result extends more generally, even when the optimal grading rule does not have a recursive structure. Under weaker distributional assumptions, the university still assigns a substantial fraction of students to the highest few grades.

\section{Optimal Grading -- Recursive Grading Rule} \label{sec:recursive}

In this section, we introduce the recursive grading rule. We first illustrate it through a uniform example and then establish its optimality and implications for grade inflation under the broader class of distributions with log-concave densities.

The recursive grading rule is constructed as follows. Let 
\begin{equation}\label{eq:gx}
    g(x):= t_{[\underline{\theta}, x]} = \arg\max_{t\in[\underline\theta,x]}t\bigl(F(x)-F(t)\bigr)
\end{equation}
denote the principal's optimal cutoff for the distribution truncated above at $x$. The university first assigns the highest grade to types in $[\theta_1,\bar{\theta}]$, where
$
\theta_1=g(\bar{\theta})
$
is the principal's optimal cutoff for the full distribution. It then assigns the second-highest grade to types in $[\theta_2,\theta_1)$, where
$
\theta_2=g(\theta_1)
$
is the principal's optimal cutoff for the remaining population below $\theta_1$.  Next, it pools types in $[\theta_3, \theta_2)$ into the third-highest grade, where $\theta_3 = g(\theta_2)$. This construction continues recursively until all types are assigned a grade.

\begin{definition}
    (Recursive grading rule). Set \(\theta_0:=\bar\theta\) and recursively define
\[
\theta_k:=g(\theta_{k-1}),
\qquad k\ge1.
\]
The recursive grading rule is the monotone partition grading rule that assigns the $k$th-highest grade to types in $[\theta_k,\theta_{k-1})$, with $\bar{\theta}$ included in the highest grade. The construction terminates if some threshold reaches $\underline{\theta}$. Otherwise, the thresholds converge to $\underline{\theta}$, and the lowest type is fully revealed.
\end{definition}

\subsection{Example: Uniform Distribution} \label{sec:uniform}

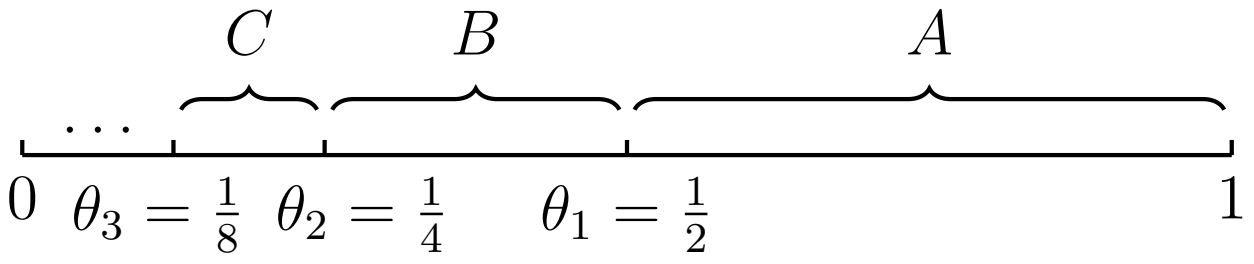
\begin{figure}[h]
    \centering
    \begin{tikzpicture}[x=5cm, y=5cm]

        \draw[thick] (0,0) -- (1.6,0);

        \draw[thick] (0,0) -- (0,0.02);
        \node[below] at (0,0) {$0$};

        \draw[thick] (1.6,0) -- (1.6,0.02);
        \node[below] at (1.6,0) {$1$};

        \draw[thick] (0.8,0) -- (0.8,0.02);
        \node[below] at (0.8,0) {$\theta_1=\frac{1}{2}$};

        \draw[thick] (0.4,0) -- (0.4,0.02);
        \node[below] at (0.45,0) {$\theta_2=\frac{1}{4}$};

        \draw[thick] (0.2,0) -- (0.2,0.02);
        \node[below] at (0.18,0) {$\theta_3=\frac{1}{8}$};

        \node[above] at (0.1,0) {$\ldots$};

\draw[
    thick,
    decorate,
    decoration={brace, amplitude=4pt}
] (0.81,0.06) -- (1.59,0.06)
    node[midway, above=6pt] {$A$};

\draw[
    thick,
    decorate,
    decoration={brace, amplitude=4pt}
] (0.41,0.06) -- (0.79,0.06)
    node[midway, above=6pt] {$B$};

\draw[
    thick,
    decorate,
    decoration={brace, amplitude=4pt}
] (0.21,0.06) -- (0.39,0.06)
    node[midway, above=6pt] {$C$};

    \end{tikzpicture}
    \caption{Recursive Grading Rule for the Uniform Example}
    \label{fig:example}
\end{figure}

Suppose the student's type $\theta$ is uniformly distributed on $[0,1]$. Then the principal's optimal cutoff for a grade pooling $[a,b]$ is
\[
t_{[a,b]}=\max\left\{a,\frac{b}{2}\right\}.
\]
Without grade information, the principal chooses cutoff $1/2$, so only types above $1/2$ are hired. Now partition the population into two grades, $[0,1/2)$ and $[1/2,1]$. In the upper grade, the principal continues to use cutoff $1/2$, so these types retain their original surplus. In the lower grade, the principal now chooses cutoff $1/4$. Types in $[1/4,1/2)$, who would not have been hired without information, are now employed and earn surplus $\theta-1/4$.
The university can repeat this procedure recursively. Separating $[1/4,1/2)$ from the remaining lower types preserves the surplus of those already employed while allowing types in $[1/8,1/4)$ to be hired. Continuing in this way yields the grading rule
\[
[1/2,1],\quad [1/4,1/2),\quad [1/8,1/4),\quad\ldots.
\]
Figure~\ref{fig:example} illustrates this recursive grading rule. It reveals just enough information for progressively lower types to be hired at progressively lower cutoffs, while preserving the surplus of types who were already employed. As a result, every type is eventually hired, eliminating the employment distortion and strictly increasing the agent's surplus. In fact, as shown in Theorem~\ref{thm:recursiveoptimality} in Section~\ref{sec:recursiveoptimality}, this recursive grading rule maximizes the agent's surplus among all monotone partition grading rules for this uniform example and, more generally, for any distribution with a log-concave density.

This partition already suggests a connection to grade inflation. Half of the population receives the highest grade, one quarter receives the second-highest grade, and each successive grade contains half as many students as the remaining population. If we label the two highest grades A and B, then $75\%$ of students receive either an A or a B.

\subsection{Optimality of the Recursive Grading Rule} \label{sec:recursiveoptimality}

It is clear that the recursive grading rule increases the agent's surplus relative to the no-information outcome. Types in the highest grade would already be employed under no information, and keeping them pooled preserves their information rents. The remaining types, who would otherwise be unemployed, are separated into additional grades and hired at progressively lower cutoffs, allowing them to earn positive rents as well.

In this section, we show that for type distributions with log-concave densities, the recursive grading rule not only improves upon the no-information outcome but in fact maximizes the agent's surplus among all monotone partition grading rules.


\begin{definition}
    (Log-concave distribution) A distribution with density \(f\) is log-concave if \(\log f\) is concave on its support.
\end{definition}


The class of log-concave distributions includes a wide range of familiar distributions, such as the uniform, normal, and exponential distributions (including their truncated versions), as well as Beta distributions with both shape parameters at least one.
Log-concavity allows densities to be increasing, decreasing, or single-peaked. Therefore, our grade-inflation results for the optimal grading rule under this class do not rely on a concentration of high-ability students.

\begin{theorem} \label{thm:recursiveoptimality}
   When the type distribution is log-concave, the recursive grading rule maximizes the agent's surplus among all monotone partition grading rules.
\end{theorem}

Under log-concavity, the principal's optimal cutoff for any interval is unique. Hence, the function $g(x)$ defined in \eqref{eq:gx} gives the unique optimal cutoff for the interval $[\underline{\theta},x]$ and is increasing in $x$. It follows that an interval with upper endpoint $b$ is efficient if and only if its lower endpoint is at least $g(b)$. The recursive grading rule therefore pools the largest efficient interval at each step. To establish its optimality, we show that the recursive grading rule minimizes the principal's surplus among all efficient grading rules. Since total surplus is fixed under efficiency, minimizing the principal's surplus is equivalent to maximizing the agent's surplus.

Let \(G(x)\) denote the principal's surplus from the truncated distribution below \(x\) under the recursive grading rule. The key implication of log-concavity is that, for every \(a\in[g(b),b]\),
\begin{equation}\label{eq:comparison}
    G(b)\le a\bigl[F(b)-F(a)\bigr]+G(a).
\end{equation}
The left-hand side is the principal's surplus from types below \(b\) under the recursive grading rule. The right-hand side is the principal's surplus from an alternative grading rule that pools types in \([a,b]\) and then applies the recursive grading rule to types below \(a\). Raising the first cutoff above \(g(b)\) increases the principal's surplus from the top pool but may reduce her surplus from the remaining lower types. Inequality~\eqref{eq:comparison} shows that, under log-concavity, the gain from the top pool weakly outweighs the loss from the lower types. Thus, any such deviation weakly increases the principal's surplus.

Although this inequality compares two grading rules with recursive continuations, it yields a bound for every efficient pool. Rearranging \eqref{eq:comparison} gives
\[
a\bigl[F(b)-F(a)\bigr]\geq G(b)-G(a).
\]
The left-hand side is the principal's surplus from an efficient pool \([a,b]\). Summing these inequalities across an arbitrary efficient partition cancels the intermediate \(G\)-terms and yields a lower bound of \(G(\bar{\theta})\) on the principal's total surplus. The Appendix extends this argument to partitions with infinitely many pools and fully revealed types. Since the recursive grading rule attains this bound, it minimizes the principal's surplus among all efficient grading rules.

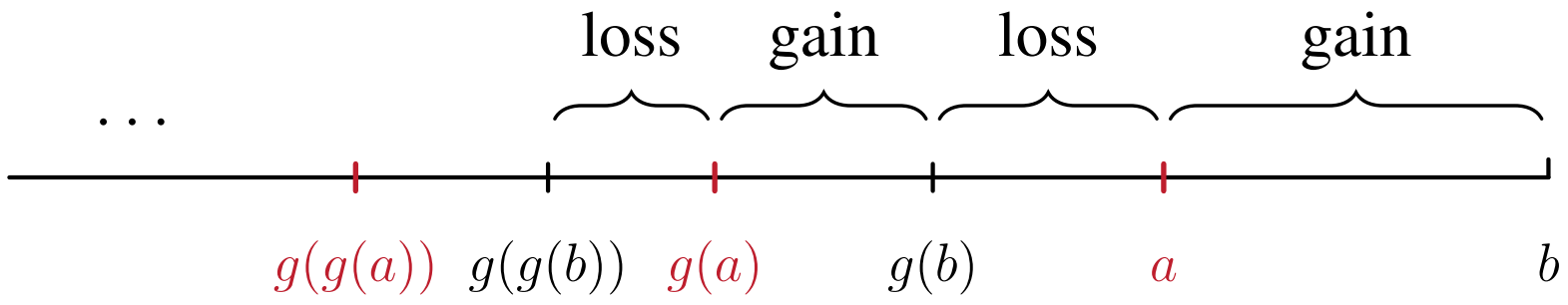
\begin{figure}[h]
    \centering
    \begin{tikzpicture}[
    scale=0.85,
    transform shape,
    x=1cm,
    y=1cm,
    font=\large,
    every node/.style={
        text height=2ex,
        text depth=0.5ex
    },
    line cap=round,
    interval brace/.style={
        decorate,
        decoration={brace,amplitude=5pt},
        line width=0.65pt
    }
]

    \coordinate (gga) at (2.7,0);
    \coordinate (ggb) at (4.2,0);
    \coordinate (ga)  at (5.5,0);
    \coordinate (gb)  at (7.2,0);
    \coordinate (a)   at (9.0,0);
    \coordinate (b)   at (12.0,0);

    \draw[line width=0.8pt] (0,0) -- (b);

    \node at (1.0,0.45) {$\cdots$};

    \foreach \p/\lab in {
        ggb/{g(g(b))},
        gb/{g(b)}
    } {
        \draw[line width=0.8pt]
            ([yshift=-3pt]\p) -- ([yshift=3pt]\p);

        \node[
            below=8pt,
            font=\normalsize
        ] at (\p) {$\lab$};
    }

    \draw[line width=0.8pt]
        (b) -- ([yshift=4pt]b);

    \node[
        below=8pt,
        font=\normalsize
    ] at (b) {$b$};

    \foreach \p/\lab in {
        gga/{g(g(a))},
        ga/{g(a)},
        a/{a}
    } {
        \draw[highlight,line width=1pt]
            ([yshift=-3pt]\p) -- ([yshift=3pt]\p);

        \node[
            below=8pt,
            text=highlight,
            font=\normalsize
        ] at (\p) {$\lab$};
    }

    \foreach \L/\R/\word in {
        ggb/ga/loss,
        ga/gb/gain,
        gb/a/loss,
        a/b/gain
    } {
        \draw[interval brace]
            ([xshift=1.5pt,yshift=13pt]\L) --
            ([xshift=-1.5pt,yshift=13pt]\R)
            node[midway,above=7pt] {\word};
    }

\end{tikzpicture}
\caption{The Principal's Surplus Change}
\label{fig:surpluschange}
\end{figure}

It remains to explain why log-concavity implies \eqref{eq:comparison}. Figure~\ref{fig:surpluschange} illustrates how the principal's surplus changes when the first cutoff is raised from $g(b)$ to $a$. The black cutoffs, $(b,g(b),g(g(b)),\ldots)$, are generated by the original recursive grading rule, while the red cutoffs, $(a,g(a),g(g(a)),\ldots)$, are generated by the modified rule. Under log-concavity, $g(x)$ is increasing, so these cutoffs interlace:
\[
b \geq a \geq g(b) \geq g(a) \geq g(g(b)) \geq g(g(a)) \geq \cdots.
\]

After the modification, the principal gains surplus from types in $[a,b]$, whose hiring cutoff rises from $g(b)$ to $a$, but loses surplus from types in $[g(b),a]$, whose cutoff falls from $g(b)$ to $g(a)$. Because the original and modified cutoffs interlace at every subsequent step, the principal's total surplus change can be decomposed into successive gain-loss pairs. In each pair, the principal gains from the higher group and loses from the lower group. Log-concavity ensures that the gain weakly exceeds the loss in every pair, so the modification weakly increases the principal's total surplus.

\subsection{Grade Inflation under Log-Concavity}\label{sec:gpainflationlogconcavity}

In the uniform example, the recursive grading rule yields wider intervals for higher grades. Because the density is constant, these wider intervals also contain more students. This gives rise to grade inflation: a large fraction of students receive the highest few grades. For nonuniform distributions, wider intervals need not contain more students. Under log-concavity, however, both conclusions continue to hold: higher grades correspond to wider intervals and are received by more students. As a result, grade inflation persists under the optimal grading rule for any distribution with a log-concave density.

\begin{proposition} \label{prop:gradeorder}
If the type distribution is log-concave, then under the optimal grading rule, higher grades correspond to wider type intervals and contain more students. 
\end{proposition}

For the first result on grade widths, we show that log-concavity implies that, for any fixed $\delta>0$, the ratio
$\frac{f(\theta+\delta)}{f(\theta)}$
is decreasing in $\theta$. This property implies that $x-g(x)$, which measures the width of the grade interval with upper endpoint $x$, is increasing in $x$. Thus, the recursive grading rule assigns wider intervals to higher grades.

For the second result on grade probabilities, when the optimal hiring cutoff $t$ is interior to an interval $[a,b]$, the principal's first-order condition gives
$
F(b)-F(t)=f(t)t.
$
Therefore, for grade $k$ with interval $[\theta_k, \theta_{k-1}]$, the probability of receiving this grade is
$
F(\theta_{k-1}) - F(\theta_k) = f(\theta_k)\,\theta_k.
$
Log-concavity implies that if $t$ is an interior optimal cutoff for $[a,b]$, then
\[
f(t)t\geq f(\theta)\theta
\qquad
\text{for all }\theta\in[\underline{\theta},t].
\]
Since $\theta_k < \theta_{k-1}$ whenever both grades $k$ and $k-1$ exist, it follows that grade $k-1$ is received by more students than grade $k$. Therefore, under log-concavity, the recursive grading rule not only assigns wider intervals to higher grades but also assigns more students to them.

A natural follow-up question is how many students receive the highest few grades. The following theorem shows that, under log-concavity, the recursive grading rule assigns a large fraction of students to the top grades.

\begin{theorem}[Grade inflation under log-concavity]
    \label{thm:inflationlogconcave}
If the type distribution is log-concave, then under the optimal grading rule, for every integer $m\geq 1$, at least
$1-(1-e^{-1})^m$
of students receive one of the highest $m$ grades. In particular, at least $e^{-1}\approx 36.8\%$ of students receive the highest grade, and at least $60.0\%$ receive one of the highest two grades.
\end{theorem}

This is because each grade contains at least a fraction $1/e$ of the remaining students. Hence, the highest $m$ grades together contain at least a fraction \(1-(1-1/e)^m\) of the total population.  To see why log-concavity gives the \(1/e\) bound, consider a remaining population with upper endpoint \(b\), let 
\[
S_b(x)
=
\Pr(\theta\ge x\mid\theta\le b)
=
\frac{F(b)-F(x)}{F(b)}, \quad h_b(x)
=
\frac{f(x)}{F(b)-F(x)}
\]
denote the survival function and hazard rate of the distribution truncated above at $b$, respectively. At an interior optimal cutoff $t$, the first-order condition gives $h_b(t)=1/t$. Log-concavity implies that $h_b$ is increasing, so
\[
\int_{\underline\theta}^{t}h_b(\theta)\,d\theta
\le
(t-\underline\theta)h_b(t)
=
\frac{t-\underline\theta}{t}
\le1,
\]
where the last inequality follows from $\underline{\theta}\geq 0$. Therefore,
\[
S_b(t)
=
\exp\left(-\int_{\underline\theta}^{t}h_b(\theta)\,d\theta\right) \geq  e^{-1}.
\]
Thus, each grade contains at least a fraction $1/e$ of the remaining students.\footnote{If the optimal hiring cutoff is the lowest type, the grade contains all remaining students and the bound is immediate.}

In particular, if we use A and B to denote the highest two grades, then at least $e^{-1} \approx 36.8\%$ of students receive an A, and at least $1-(1-e^{-1})^2 \approx 60.0\%$ receive either an A or a B. This provides a theoretical explanation for the large share of A and B grades as a consequence of the university's optimal information design. A university that places greater weight on student surplus does not reserve its highest grades for small groups of exceptional students. Instead, it uses coarse grades at the top to preserve information rents while providing enough information about lower types to secure their employment.

\subsection{Discussion of power distributions} \label{sec:discussionpower}

Our results under log-concavity are closely related to \citet{Ali2022}, although the two papers address different economic questions. We study a university's information-design problem, whereas they study consumers' voluntary disclosure of verifiable evidence. In their monopoly model with rich evidence, finding a consumer-optimal equilibrium reduces to the same optimization over efficient interval partitions as finding the agent's preferred efficient grading rule in our model.

They establish that the greedy segmentation, which coincides with our recursive grading rule, is optimal for the power family \(F(\theta)=(\theta/\bar{\theta})^{\alpha}\) on \([0,\bar{\theta}]\), with \(\alpha>0\). When \(\alpha\geq 1\), the power distribution is log-concave. Our results therefore recover their optimality conclusion, extend it to log-concave distributions beyond the power family, and establish quantitative bounds on the share of students receiving the highest grades.

When $0<\alpha<1$, the density is not log-concave, but the recursive grading rule remains optimal, as shown in \citet{Ali2022}, and higher grades still correspond to wider intervals and are received by more students than lower grades. The grade-inflation result, however, need not hold. The fraction of students receiving one of the highest $m$ grades is \(1-(1+\alpha)^{-m}\), which approaches zero for any fixed $m$ as $\alpha\to 0$. The reason is that the type distribution becomes increasingly concentrated near zero as $\alpha\to 0$, leaving little probability mass in the high-grade intervals. Consequently, each higher grade may contain more students than any individual lower grade, yet most students are still spread across the many lower grades.

\section{Grade Inflation in More General Settings} \label{sec:generalinflation}

Section~\ref{sec:recursive} establishes that, under log-concavity, the recursive grading rule is agent-optimal and assigns a large fraction of students to the highest few grades. Outside this class, the recursive construction need not remain optimal. In this section, we show that grade inflation is nevertheless more robust than the recursive characterization itself: under either increasing density or an increasing hazard rate, an optimal grading rule still assigns a large fraction of students to the highest few grades, even though its cutoffs may not be recursive and grade sizes may not be monotonically ordered.




\subsection{Bounds for Optimal Grading Cutoffs} \label{sec:bounds}

When the optimal grade cutoffs are not recursive, the principal's optimal hiring cutoff for the remaining population no longer pins down the next grade cutoff exactly, but it helps to provide a bound, as shown in Lemma~\ref{lem:cutoffbounds} below. This bound will be useful for establishing grade inflation under more general conditions.

Let \(\theta_0^*=\bar{\theta}>\theta_1^*>\theta_2^*>\cdots\) denote the optimal cutoffs under an agent-optimal grading rule, and let \(g(b)\) denote the principal's optimal cutoff for the distribution truncated above at \(b\), as defined in \eqref{eq:gx}.

\begin{lemma} \label{lem:cutoffbounds}
    
    (Bounds on optimal cutoffs) Suppose that the type distribution has either a weakly increasing density or a weakly increasing hazard rate. For every \(k\ge0\), whenever $\theta_{k+2}^*$ exists, 
    \begin{equation}\label{cutoffbounds}
         \theta_{k+2}^* < g(\theta_k^*) \le \theta_{k+1}^*.
    \end{equation}
\end{lemma}

To illustrate the lemma, we first establish a necessary condition for optimality: two adjacent grades cannot be merged if the resulting pool would remain efficient. Consider two adjacent grades, $[c,a]$ and $[a,b]$, with $c<a<b$. Because the grading rule is efficient, the principal retains $c$ from every type in the lower grade and $a$ from every type in the upper grade. Suppose that the merged pool $[c,b]$ were also efficient. The principal would then choose cutoff $c$ after the merger. Total surplus would remain unchanged, while the agent's expected surplus would strictly increase.
Since the university places greater weight on the agent's surplus, its payoff would also strictly increase, contradicting optimality.

For any interval $[\underline{\theta},x]$, the principal's payoff from setting cutoff $t$ is $t[F(x)-F(t)].$ Under either of the conditions considered here—weakly increasing density or weakly increasing hazard rate—this objective is single-peaked with a unique maximizer at $g(x)$. Consequently, a grade interval $[a,b]$ is efficient if and only if $a\geq g(b)$. Grade $k+1$ corresponds to the interval $[\theta_{k+1}^*,\theta_k^*]$, so efficiency requires $\theta_{k+1}^*\geq g(\theta_k^*).$ If, in addition, $\theta_{k+2}^*\geq g(\theta_k^*)$, then grades $k+1$ and $k+2$ could be merged while preserving efficiency, contradicting optimality. Thus, whenever $\theta_{k+2}^*$ exists,
\[
\theta_{k+2}^*
<
g(\theta_k^*)
\leq
\theta_{k+1}^*.
\]
This condition is substantially weaker than the recursive condition
$\theta_{k+1}^*=g(\theta_k^*),$
which pins down the next grade cutoff exactly as the principal's optimal hiring cutoff for the remaining population. Lemma~\ref{lem:cutoffbounds} instead provides a bound on where the next cutoff can lie.


Therefore, the university may choose a smaller top grade than the recursive construction would prescribe, but it cannot divide the upper population into excessively many grades. In particular, the next two grades together contain strictly more students than the principal would hire if the remaining population were pooled.
This links the principal's optimal hiring decision directly to the concentration of students in the optimal grade distribution.

\subsection{Grade Inflation under an Increasing Density} \label{sec:increasingdensity}

In this section, we characterize grade inflation when the type density is weakly increasing. This class includes, among others, the uniform distribution, Beta$(\alpha,\beta)$ distributions with $\alpha\geq 1$ and $\beta\leq 1$, and power distributions with $\alpha\geq 1$. The class of weakly increasing densities overlaps with the class of log-concave densities, but neither contains the other; in particular, weakly increasing density also allows distributions that are not log-concave.

\begin{theorem}[Grade inflation under an increasing density]
\label{thm:increasingdensity}
If $f$ is weakly increasing, then an optimal grading rule assigns at least \(1-(1/2)^m\)of students to the highest $2m$ grades for every integer $m\geq 1$. In particular, at least $50\%$ of students receive one of the highest two grades, and at least $75\%$ receive one of the highest four grades.
\end{theorem}

Why does a majority of students receive one of the highest two grades? Consider a remaining population with upper endpoint $b$. If the principal's optimal hiring cutoff $t$ is interior, then $t=g(b)$ and the first-order condition gives
$
F(b)-F(t)=t f(t).
$
Because the density is weakly increasing,
\[
F(t)
=
\int_{\underline{\theta}}^{t} f(\theta)\,d\theta
\leq
(t-\underline{\theta})f(t)
\leq
t f(t).
\]
Combining this inequality with the first-order condition yields
$
F(t)\le F(b)-F(t),
$
or equivalently,
\[
F(t)=F(g(b))\leq \frac{1}{2}F(b).
\]
Thus, without any further information about the remaining population, the principal would hire at least half of it.\footnote{The same conclusion continues to hold when a weakly increasing density has jumps; we discuss this case in the Appendix.}

By the grade cutoff bounds in Lemma~\ref{lem:cutoffbounds}, the next two optimal grades must together contain strictly more students than this hired group. Hence,
\[
F(\theta_{k+2}^*)
<
F(g(\theta_k^*))
\leq
\frac{1}{2}F(\theta_k^*).
\]
Starting from \(F(\theta_0^*)=1\) and iterating this inequality yields
$F(\theta_{2m}^*)<2^{-m},$
which proves the theorem.

When choosing the hiring cutoff, the principal balances the benefit of retaining more output from each hired agent against the loss from excluding additional types. When the density is weakly increasing, this tradeoff leads the principal to hire at least half of the remaining population. The university therefore has no incentive to split this employable upper group into too many grades. If the highest two grades together contained no more than half of the remaining population, they could be merged while preserving efficiency and increasing student surplus.

The same logic applies after removing the highest two grades. Among the students who remain, the next two grades must again contain more than half. The concentration in higher grades is therefore not confined to a single large top grade: it reflects a geometric decline in the population remaining below successive pairs of grades.

Calling the two highest grades A and B, the theorem establishes that a majority of students receive either A or B without requiring A itself to be more common than B. The university may adjust the relative sizes of these two grades to improve the allocation of students' information rents. What optimality rules out is making their combined share too small.

\subsection{Grade Inflation under an Increasing Hazard Rate}  \label{sec:increasinghazardrate}

In this section, we show that the grade-inflation phenomenon persists under the broader condition of an increasing hazard rate. As shown in Figure~\ref{fig:hazard}, the class of increasing-hazard-rate distributions includes both distributions with increasing densities and log-concave distributions, but requires neither property. In particular, it allows densities that decrease over part or all of the support. For example, a distribution with a piecewise-constant hazard rate that jumps upward has an increasing hazard rate but has neither an increasing  density nor a log-concave density.


\begin{theorem}[Grade inflation under an increasing hazard rate]
\label{thm:increasinghazardrate}
If the type distribution has a weakly increasing hazard rate, then an optimal grading rule assigns at least \(1-(1-e^{-1})^m\) of students to the highest $2m$ grades for every integer $m\geq 1$. In particular, at least $e^{-1}\approx 36.8\%$ of students receive one of the highest two grades, and at least $60.0\%$ receive one of the highest four grades.
\end{theorem}

In Section~\ref{sec:gpainflationlogconcavity}, we show that when the type distribution has an increasing hazard rate, the principal hires at least a fraction $1/e$ of the remaining population for any truncated distribution.\footnote{The increasing-hazard-rate property is preserved under truncation from above.} By Lemma~\ref{lem:cutoffbounds}, the highest two grades together contain strictly more students than this hired group. Thus, each successive pair of grades contains at least a fraction $1/e$ of the remaining students. Iterating this argument establishes the theorem.

As in the increasing-density case, an increasing hazard rate means that raising the hiring cutoff excludes an increasingly large fraction of types. The principal therefore cannot optimally restrict employment to an arbitrarily small upper tail of any truncated population: even without further information, she would hire at least a fraction $1/e$ of the remaining students. The optimal grading rule must then place strictly more than this fraction in the next two grades. Relative to Theorem~\ref{thm:increasingdensity}, the weaker increasing-hazard-rate condition reduces the guaranteed hiring  share from $1/2$ to $1/e$.


%


%


Theorems~\ref{thm:increasingdensity} and~\ref{thm:increasinghazardrate} establish lower bounds for consecutive pairs of grades. They do not place a lower bound on the share of students in any individual grade, nor do they imply that A is more common than B. Instead, they bound the combined share of each successive pair from below, with stronger cumulative guarantees as additional pairs are included. Although these bounds  are weaker than those obtained under log-concavity, this does not imply that the actual concentration of students in the highest grades must be lower.

The findings in this section show that grade inflation is a robust feature of optimal grading rules for a broad class of type distributions. When the university places greater weight on student surplus, it avoids distinctions that allow the principal to extract more output without improving employment. As a result, high grades need not be reserved for small groups of exceptional students. Under an increasing density, A and B together must be awarded to a majority of students; under an increasing hazard rate, the highest few grades must still account for a substantial share of the population.


\section{Conclusion} \label{sec:conlusion}

This paper studies the optimal grading rule for a university that cares about the welfare of both its students and the employer. We show that when the university places greater weight on student welfare, the optimal grading rule assigns a large fraction of students to the highest few grades. Grade inflation therefore arises naturally as a consequence of the university's optimal information design.

Some may argue that an A should be reserved for a small group of exceptional students. Ironically, doing so may hurt these very students, because revealing their abilities more precisely allows the employer to extract more surplus from hiring them. Pooling high-ability students with a broader group can instead preserve their information rents.

\begin{appendices}

\section{Proofs}

\subsection{Proof of Lemma \ref{lem:optimalcutoff}}

\begin{proof}
    Incentive compatibility requires \(q_s\) to be nondecreasing and implies the envelope condition
\[
U_a^s(\theta)
=
U_a^s(a)+\int_a^\theta q_s(z)\,dz.
\]
The principal optimally sets the lowest type’s surplus to zero. Any nondecreasing hiring rule taking values in \([0,1]\) can be represented as a lottery over deterministic cutoff rules, possibly including a rule that never hires. Under the envelope condition, the principal’s revenue is the corresponding average of the revenues generated by these cutoff rules. A deterministic cutoff maximizing \(t(1-F(t\mid s))\) therefore attains the highest revenue. The stated policy is incentive compatible and individually rational.
\end{proof}

\subsection{Proof of Proposition \ref{prop:efficiency}}

\begin{proof}
Consider a pool $[a,b]$ with optimal cutoff $t=t_{[a,b]}$.
Fully reveal the types in $[a,t)$ and keep $[t,b]$ pooled.
The cutoff $t$ remains optimal in the upper pool, since it maximizes
$z[F(b)-F(z)]$ on $[a,b]$ and hence on $[t,b]$; the
lowest-maximizer convention continues to select it. Previously
employed types retain their original surplus, while previously
unemployed types are hired under full revelation and still receive
zero surplus. Agent surplus is unchanged, and principal surplus
increases by $\int_a^t\theta\,dF(\theta)$.

There are at most countably many nondegenerate pools, so applying
this modification to all pools produces an efficient monotone
partition. Its increase in principal surplus is exactly the output
lost under the original rule. This increase is strictly positive
when the original rule is inefficient and strictly raises the
university's payoff for every $\lambda\ge0$. Thus every optimal
rule is efficient.
\end{proof}

\subsection{Proof of Proposition \ref{prop:feasibleset}}

\begin{proof}
We first verify that the agent-preferred efficient outcome is
attained. Identify types with their quantiles, using $F^{-1}(0)
=\underline\theta$ and $F^{-1}(1)=\bar\theta$, where the latter
may be infinite. Up to null endpoint assignments, a monotone
partition is represented by a closed set
$K\subseteq[0,1]$ containing $0$ and $1$: complementary intervals
are pooled, and the remaining points are fully revealed. The
partition is efficient exactly when each complementary interval
$(u,v)$ satisfies
\[
 F^{-1}(u)(v-u)\ge F^{-1}(z)(v-z)
 \qquad\text{for every }z\in[u,v).
\]
These constraints define a closed subset of the compact space of
closed subsets of $[0,1]$ under the Hausdorff metric. Indeed,
the endpoints of each complementary interval of a limiting set
are limits of endpoints of corresponding complementary intervals,
so the inequalities pass to the limit. Its lower endpoint satisfies
$u<1$, ensuring that $F^{-1}(u)$ is finite even on unbounded
support.

For an efficient partition, principal surplus equals
\[
 \int_0^1F^{-1}\!\left(\max(K\cap[0,u])\right)\,du.
\]
This is continuous in $K$. Under Hausdorff convergence, the lower
boundaries inside the integrand converge almost everywhere; the
only possible exceptions are right endpoints of complementary
intervals, a countable set. The integrand is bounded by
$F^{-1}(u)$, whose integral is $\mathbb E[\theta]<\infty$, so
dominated convergence applies. Since full revelation is feasible,
an efficient rule minimizing principal surplus exists. It maximizes
agent surplus among efficient rules, because their total surplus is
fixed. Proposition~\ref{prop:efficiency}'s refinement preserves agent surplus, so this
is also a maximum over all monotone partitions.

Take an efficient rule $\pi$ attaining $C$. For any
$\mu\in[\underline\theta,\bar\theta]$, fully reveal types above
$\mu$ and retain its partition below $\mu$. If $\mu$ cuts an
efficient pool $[a,b]$, the remaining pool $[a,\mu]$ is efficient,
since, for every $t\in[a,\mu]$,
\begin{align*}
 a[F(\mu)-F(a)]-t[F(\mu)-F(t)]
 &=a[F(b)-F(a)]-t[F(b)-F(t)]\\
 &\quad +(t-a)[F(b)-F(\mu)]\ge0.
\end{align*}
The resulting agent surplus,
\[
 \int_{\underline\theta}^{\mu}
 U_a^{\pi(\theta)}(\theta)\,dF(\theta),
\]
varies continuously from zero to $x^C$; when
$\bar\theta=\infty$, the last value is the limit as
$\mu\to\infty$ and is attained by $\pi$. All these rules are
efficient, and no efficient rule yields agent surplus outside
$[0,x^C]$. Therefore their welfare outcomes are exactly the
segment joining $B$ and $C$.

To locate $C$ relative to the other benchmarks, observe that
\[
 x^D-x^A=\int_{\underline\theta}^{t_0}\theta\,dF(\theta).
\]
If $x^A=x^D$, no information is efficient. The principal can ignore
any grade information, so her surplus under any rule is at least
$y^A$. Agent surplus therefore cannot exceed
$\mathbb E[\theta]-y^A=x^A$, which no information attains.
Hence $x^C=x^A=x^D$.

Otherwise $t_0>\underline\theta$. Splitting the population at
$t_0$ preserves the rents above $t_0$ and gives positive rents to
some previously unemployed types below it.
Thus $x^C>x^A$.

Finally, every informative monotone partition reveals a threshold
$z\in(\underline\theta,\bar\theta)$. If $z\le t_0$, the
principal can preserve her no-information revenue above $t_0$
and earn additional positive revenue from types below $z$.
If $z>t_0$, using cutoff $t_0$ below $z$ and cutoff $z$ above
it raises her revenue by $(z-t_0)[1-F(z)]>0$.
Hence every informative monotone partition gives her strictly
more than $y^A$. A rule attaining $C$ is efficient and therefore
informative when no information is inefficient. Consequently,
\[
 x^C=\mathbb E[\theta]-U_p(\pi)
 <\mathbb E[\theta]-y^A=x^D.
\]
This completes the proof.
\end{proof}

\subsection{Proof of Theorem \ref{thm:recursiveoptimality}}

\begin{proof}
Suppose $f$ is log-concave.

\paragraph{Step 1: hiring cutoffs and the recursive candidate.}
Log-concavity implies that $f(t+v)/f(t)$ is nonincreasing in $t$
for each fixed $v\ge0$. Hence
\[
 \frac1{h_b(t)}
 =\int_0^{b-t}\frac{f(t+v)}{f(t)}\,dv
\]
is nonincreasing, so every upper truncation has a nondecreasing
hazard rate. The integral extends to infinity when $b=\infty$.
More generally, an increasing hazard rate is preserved by upper
truncation because
\[
 h_b(t)=\frac{h_{\bar\theta}(t)}
 {1-[1-F(b)]/[1-F(t)]},
\]
whose numerator is nondecreasing and whose positive denominator is
nonincreasing. A nondecreasing density also implies a
nondecreasing hazard rate.

Whenever $h_b$ is nondecreasing,
\[
 \frac{d}{dt}\{t[F(b)-F(t)]\}
 =[F(b)-F(t)][1-t h_b(t)]
\]
for almost every interior $t$. Since $t h_b(t)$ is strictly
increasing for positive $t$, the principal's revenue is
single-peaked with a unique maximizer $g(b)<b$. On unbounded
support, the maximizer is finite because
\[
 t[1-F(t)]\le\int_t^\infty\theta\,dF(\theta)\longrightarrow0  \qquad\text{as }t\to\infty.
\]
It follows that
\begin{equation}\label{eq:app-gpa-pool-cutoff}
 t_{[a,b]}=\max\{a,g(b)\},\qquad
 [a,b]\text{ is efficient if and only if }a\ge g(b).
\end{equation}
Adding the optimality inequalities for different upper endpoints
shows that $g$ is nondecreasing. Uniqueness and continuity of the
objective also imply that $g$ is continuous at finite upper
endpoints. These cutoff properties require only the
increasing-hazard-rate condition and will also be used in Lemma~\ref{lem:cutoffbounds}.

Under log-concavity, the density is continuous in the interior.
For $p=g(b)>\underline\theta$, the first-order condition is
\begin{equation}\label{eq:app-gpa-foc}
 F(b)-F(p)=pf(p).
\end{equation}
If $p=\underline\theta$, right-sided optimality instead gives
\begin{equation}\label{eq:app-gpa-boundary-foc}
 F(b)-F(p)\le pf(p^+),
\end{equation}
where $f(p^+)$ is the right limit. Endpoint expressions involving
$f$ below are interpreted through the corresponding one-sided limit.

Starting from any upper endpoint $b$, the recursive cutoffs reach
or converge to $\underline\theta$. Indeed, after the first step
they are finite, and a limit strictly above $\underline\theta$
would be a fixed point of the continuous function $g$, contradicting
$g(x)<x$. Every recursive pool is efficient by
\eqref{eq:app-gpa-pool-cutoff}. Consequently, with payoffs measured
using the original measure $dF$, the function $G$ satisfies
\begin{equation}\label{eq:app-gpa-recursive-value}
 \begin{split}
 0\le G(b)&\le\int_{\underline\theta}^b\theta\,dF(\theta),\\
 G(b)&=g(b)[F(b)-F(g(b))]+G(g(b)).
 \end{split}
\end{equation}
These are properties of the specified recursive construction;
no optimality of its continuation is being assumed.

\paragraph{Step 2: the inequality supplied by log-concavity.}
Fix a finite $a\in(\underline\theta,\bar\theta)$ and put $w=g(a)$.
We claim that
\begin{equation}\label{eq:app-gpa-weighted-inequality}
 (a-r)r f(r)-(a-w)[F(a)-F(r)]\ge0
 \qquad(w\le r\le a),
\end{equation}
with strict inequality when $w<r<a$.
The expression equals zero at $r=a$ and is nonnegative at $r=w$
by \eqref{eq:app-gpa-foc} or
\eqref{eq:app-gpa-boundary-foc}. Since $w>0$, its derivative for
almost every $r\in(w,a)$ is
\begin{align*}
 &\frac{d}{dr}\bigl\{(a-r)r f(r)-(a-w)[F(a)-F(r)]\bigr\}\\
 &\qquad=f(r)(a-r)r
 \left[(\log f)'(r)+\frac{2-w/a}{r}
                    -\frac{w/a}{a-r}\right].
\end{align*}
The derivative $(\log f)'$ has a nonincreasing version, and
\[
 \frac{d}{dr}\left(\frac{2-w/a}{r}-\frac{w/a}{a-r}\right)
 =-\frac{2-w/a}{r^2}-\frac{w/a}{(a-r)^2}<0.
\]
Thus the sign of the derivative of the expression in braces can
change only from positive to negative, and its sign factor is
strictly decreasing. The expression cannot have an interior
minimum. Its endpoint values therefore imply
\eqref{eq:app-gpa-weighted-inequality}; strict decrease of the sign
factor gives strict positivity in the interior. Local absolute
continuity of $\log f$ and one-sided endpoint limits justify the
argument without differentiability of $f$.

Now take $p=g(b)$ and $a\in[p,b]$, with $a$ finite, and put $w=g(a)$.
When $p>\underline\theta$, \eqref{eq:app-gpa-foc} gives
\begin{align}
 &(a-p)[F(b)-F(a)]-(p-w)[F(a)-F(p)]\notag\\
 &\qquad=(a-p)p f(p)-(a-w)[F(a)-F(p)]\ge0.
 \label{eq:app-gpa-paired-change}
\end{align}
Here $w\le p\le a$, so the inequality follows from
\eqref{eq:app-gpa-weighted-inequality}. Cases with $a=p$ or $a=b$
are immediate. If $p=\underline\theta$, then $w=p$, and the
negative term on the left is zero, so the same inequality holds.

\paragraph{Step 3: comparison of two recursive constructions.}
Compare recursion below $b$ with a pool $[a,b]$ followed by recursion
below $a$, where $g(b)\le a\le b$ and $a$ is finite. For this
comparison, set
\[
 a_0=a,\quad b_0=b,\qquad
 a_{j+1}=g(a_j),\quad b_{j+1}=g(b_j).
\]
After either sequence reaches $\underline\theta$, keep its
subsequent terms equal to $\underline\theta$. Monotonicity of
$g$ gives the interlacing order
\[
 b_j\ge a_j\ge b_{j+1}\ge a_{j+1}\qquad(j\ge0).
\]
On $[a_j,b_j]$, the modification raises the retained amount from
$b_{j+1}$ to $a_j$. On $[b_{j+1},a_j]$, it lowers that amount from
$b_{j+1}$ to $a_{j+1}$. The aggregate change over these two groups is
\[
 (a_j-b_{j+1})[F(b_j)-F(a_j)]
 -(b_{j+1}-a_{j+1})[F(a_j)-F(b_{j+1})]\ge0
\]
by \eqref{eq:app-gpa-paired-change}.
The pairs exhaust the population below $b$. Their changes are
absolutely summable, since both retained-output schedules lie
between zero and $\theta$, whose expectation is finite. Summing
therefore gives
\begin{equation}\label{eq:app-gpa-one-step}
 G(b)\le a[F(b)-F(a)]+G(a),\qquad g(b)\le a\le b.
\end{equation}
When $b=\infty$, this statement uses finite $a$ only.

The inequality is strict if $g(b)<a<b$. To see this, let $p=g(b)$.
If $p>\underline\theta$, then
\[
 \left.\frac{d}{dt}\{t[F(a)-F(t)]\}\right|_{t=p}
 =F(a)-F(b)<0,
\]
so single-peakedness gives $g(a)<p$.
The first paired change is then strictly positive by
\eqref{eq:app-gpa-weighted-inequality}. If
$p=\underline\theta$, its value is
$(a-\underline\theta)[F(b)-F(a)]>0$. Thus
\begin{equation}\label{eq:app-gpa-strict-one-step}
 G(b)<a[F(b)-F(a)]+G(a)
 \quad\text{whenever }g(b)<a<b.
\end{equation}

\paragraph{Step 4: the structure of an optimal partition.}
Proposition~\ref{prop:feasibleset} establishes that an agent-surplus maximizer exists.
Every such maximizer is efficient. Indeed, if a pool $[a,b]$
has an optimal hiring cutoff $t>a$, splitting it into the two
pools $[a,t)$ and $[t,b]$ preserves the rents of types in the
upper pool. The lower pool has an optimal cutoff strictly below
$t$, because revenue at $t$ is zero while some positive cutoff
below $t$ yields positive revenue. Thus some previously unemployed
types obtain strictly positive rents, contradicting agent optimality.

We next establish a structural property of an agent-optimal
partition that requires only a nondecreasing hazard rate and will
also be used in Lemma~\ref{lem:cutoffbounds}.

For an efficient agent-optimal rule, collect all pool endpoints and
fully revealed types into the closed set obtained by removing the
open interiors of its nondegenerate pools. Suppose this set contains
$a<c<b$ with $a\ge g(b)$. Replacing everything in $[a,b]$ by one
pool is efficient by \eqref{eq:app-gpa-pool-cutoff}. No affected
type loses rent. Types in $(c,b)$ previously faced retained amounts
of at least $c$, so their aggregate gain is at least
\[
 (c-a)[F(b)-F(c)]>0,
\]
contradicting optimality.

Continuity of $g$ and $g(x)<x$ rule out an accumulation of such
boundary or revealed points at any finite $x>\underline\theta$,
including a finite upper endpoint: three sufficiently close points
would satisfy the preceding merging condition. If
$\bar\theta=\infty$, the set of finite boundary and revealed
points is also bounded above. Otherwise, choose $a<c$ from that
set with $a\ge g(\infty)$ and merge the entire tail $[a,\infty)$.
This efficient merger increases agent surplus by at least
$(c-a)[1-F(c)]>0$, another contradiction.

There is therefore a highest pool, followed by a finite or countable
sequence of nonempty pools whose boundaries can accumulate only at
$\underline\theta$. The remaining revealed set is countable and
has zero probability. Thus the optimal cutoffs $\theta_k^*$
reach or converge to $\underline\theta$. In ranking these
grades, probability-zero endpoint assignments are ignored.

\paragraph{Step 5: global optimality.}
Efficiency implies
$\theta_{k+1}^*\ge g(\theta_k^*)$. Applying
\eqref{eq:app-gpa-one-step} to each optimal pool and summing gives
\[
 \sum_{k=0}^{n-1}\theta_{k+1}^*
       [F(\theta_k^*)-F(\theta_{k+1}^*)]
 \ge G(\bar\theta)-G(\theta_n^*).
\]
If the rule has finitely many grades, summing over all of them
eliminates the terminal term, since there is no population below
$\underline\theta$. Otherwise, by
\eqref{eq:app-gpa-recursive-value},
\[
 0\le G(\theta_n^*)
 \le\int_{\underline\theta}^{\theta_n^*}\theta\,dF(\theta)
 \longrightarrow0.
\]
Taking the limit shows that the principal receives at least
$G(\bar\theta)$ under an agent-optimal rule. The feasible recursive
rule attains exactly this value. Because all efficient rules have
total surplus $\mathbb E[\theta]$, recursion maximizes agent
surplus among all admissible monotone partitions.

Moreover, equality requires
$\theta_{k+1}^*=g(\theta_k^*)$ for every nonempty pool. Any strict
inequality would create a positive gap in
\eqref{eq:app-gpa-strict-one-step} that persists after summing all
pools. Thus every agent-optimal rule has the recursive partition,
up to grade labels and sets of probability zero. This also justifies
referring to the optimal rule in Proposition~\ref{prop:gradeorder} and Theorem~\ref{thm:inflationlogconcave}.
\end{proof}

\subsection{Proof of Proposition \ref{prop:gradeorder}}

\begin{proof}
By Theorem~\ref{thm:recursiveoptimality}, the optimal cutoffs are recursive.
First consider grade widths. Fix finite endpoints satisfying
$\underline\theta<b<b+\delta\le\bar\theta$, with $\delta>0$,
and put $p=g(b)$. The interior or
lower-endpoint optimality condition gives
\[
 \frac{F(b)-F(p)}{f(p)}\le p,
\]
where $f(p^+)$ is used if $p=\underline\theta$.
Such a boundary optimum requires $\underline\theta>0$ and
$f(\underline\theta^+)>0$.

Log-concavity makes $f(t+\delta)/f(t)$ nonincreasing in $t$.
Integrating the resulting comparison over $t\in[p,b]$ gives
\[
 \frac{F(b+\delta)-F(p+\delta)}{f(p+\delta)}
 \le\frac{F(b)-F(p)}{f(p)}\le p.
\]
Consequently, the derivative of $t[F(b+\delta)-F(t)]$ at
$t=p+\delta$ is at most $-\delta f(p+\delta)<0$.
Single-peakedness implies $g(b+\delta)<g(b)+\delta$.
Hence $b-g(b)$ is strictly increasing in finite $b$, and
\[
 \theta_k-\theta_{k+1}
 <\theta_{k-1}-\theta_k
\]
whenever both grades exist and $\theta_{k-1}<\infty$.
If $\bar\theta=\infty$, the highest interval has infinite width
and the next has finite width, so that comparison is immediate.

For probabilities, let $p=g(b)>\underline\theta$.
Choose a supporting slope $\sigma$ of $\log f$ at $p$, so that
$f(t)\le f(p)e^{\sigma(t-p)}$ for every interior $t$.
The first-order condition implies $\sigma\ge-1/p$.
Indeed, if $\sigma<-1/p$, then
\[
 p f(p)=\int_p^b f(t)\,dt
 \le f(p)\int_0^{\infty}e^{\sigma v}\,dv
 =\frac{f(p)}{-\sigma}<p f(p),
\]
a contradiction. Thus, for $0<q<p$ in the support,
\[
 \log\frac{qf(q)}{pf(p)}
 \le\log\frac qp+\sigma(q-p)
 \le\log\frac qp-\frac{q-p}{p}<0.
\]
The comparison extends to a lower endpoint by a right limit; if
$qf(q)=0$, it is immediate.

Now set $p=\theta_k$ and $q=\theta_{k+1}$ for two nonempty
consecutive grades. The upper grade has probability
\[
 F(\theta_{k-1})-F(p)=pf(p).
\]
If $q>\underline\theta$, the next grade has probability $qf(q)$,
which is strictly smaller. If $q=\underline\theta$, its probability
instead satisfies
\[
 F(p)-F(q)\le qf(q^+)<pf(p)
\]
by lower-endpoint optimality. Therefore higher nonempty grades have
strictly wider intervals and strictly larger probabilities. In
particular, the weak orderings hold as well.
\end{proof}

\subsection{Proof of Theorem \ref{thm:inflationlogconcave}}

\begin{proof}
We derive a hiring-share bound using only the increasing-hazard-rate
condition, which holds under log-concavity by the proof of Theorem~\ref{thm:recursiveoptimality}.
Fix $b>\underline\theta$ and put $p=g(b)$. If
$p=\underline\theta$, all remaining types are hired and the bound
is immediate. Otherwise, the nonnegative left derivative of
$t[F(b)-F(t)]$ at its maximum gives
\[
 p h_b(p^-)\le1,
\]
where $h_b(p^-)$ denotes the left limit. This formulation also
allows a jump in the hazard rate. Monotonicity therefore gives
$h_b(t)\le h_b(p^-)\le1/p$ for $t<p$.
Since $S_b(\underline\theta)=1$ and
$S_b'(t)/S_b(t)=-h_b(t)$ almost everywhere,
\begin{equation}\label{eq:app-gpa-hiring-share}
 \begin{split}
 S_b(p)
 &=\exp\!\left(-\int_{\underline\theta}^{p}h_b(t)\,dt\right)\\
 &\ge\exp\!\left(-\frac{p-\underline\theta}{p}\right)
 \ge e^{-1}.
 \end{split}
\end{equation}
Under log-concavity, Theorem~\ref{thm:recursiveoptimality} identifies the optimal rule as the
recursive rule. Applying \eqref{eq:app-gpa-hiring-share} with
$b=\theta_{k-1}$ and $p=\theta_k$ gives
\[
 F(\theta_k)\le(1-e^{-1})F(\theta_{k-1}).
\]
Starting from $F(\theta_0)=1$ and iterating,
\[
 1-F(\theta_m)\ge1-(1-e^{-1})^m.
\]
The left-hand side is the share receiving one of the highest $m$
grades. If fewer than $m$ nonempty grades exist, those grades
contain the entire population and the bound is immediate.
The numerical conclusions follow by taking $m=1$ and $m=2$.
\end{proof}

\subsection{Proof of Lemma \ref{lem:cutoffbounds}}

\begin{proof}
Assume a nondecreasing density or a nondecreasing hazard rate, as in
Theorems~\ref{thm:increasingdensity} and~\ref{thm:increasinghazardrate}. The former implies the latter. The structural
argument in Step~4 of Theorem~\ref{thm:recursiveoptimality}'s proof used only the
increasing-hazard-rate condition, so every agent-optimal rule admits
the descending sequence of nonempty grades $\theta_k^*$.

Fix $k\ge0$ for which grades $k+1$ and $k+2$ both exist.
Efficiency of grade $k+1$, whose interval is
$[\theta_{k+1}^*,\theta_k^*]$, requires
\[
 g(\theta_k^*)\le\theta_{k+1}^*.
\]
If $\theta_{k+2}^*\ge g(\theta_k^*)$, the two grades could be
merged into the efficient pool $[\theta_{k+2}^*,\theta_k^*]$.
The lower grade's rents would be unchanged, while aggregate rents
in the upper grade would increase by
\[
 (\theta_{k+1}^*-\theta_{k+2}^*)
 [F(\theta_k^*)-F(\theta_{k+1}^*)]>0.
\]
This contradicts agent optimality. Therefore
\[
 \theta_{k+2}^*<g(\theta_k^*)\le\theta_{k+1}^*.
\]
\end{proof}

\subsection{Proof of Theorem \ref{thm:increasingdensity}}

\begin{proof}
Fix a remaining population with upper endpoint
$b>\underline\theta$, and put $p=g(b)$.
We first show that
\[
 F(g(b))\le\frac12 F(b).
\]
If $p=\underline\theta$, this follows immediately from $F(p)=0$.
Otherwise, the nondecreasing density has a finite left limit at $p$.
The left derivative of the principal's revenue
$t[F(b)-F(t)]$ must be nonnegative at its maximizer, so
\[
 F(b)-F(p)\ge p f(p^-),
\]
where $f(p^-)$ denotes the left limit of the density at $p$.
Moreover, monotonicity of the density and
$\underline\theta\ge0$ imply
\[
 F(p)
 =\int_{\underline\theta}^{p}f(t)\,dt
 \le(p-\underline\theta)f(p^-)
 \le p f(p^-).
\]
Combining these inequalities gives
\[
 F(p)\le F(b)-F(p),
\]
and hence $F(g(b))\le F(b)/2$.
This argument also covers densities with jumps.

Now fix an integer $m\ge1$. If the optimal rule has fewer than
$2m$ nonempty grades, those grades contain the entire population
and the result is immediate. Otherwise, Lemma~\ref{lem:cutoffbounds} and strict
monotonicity of $F$ imply, for $k=0,2,\ldots,2m-2$,
\[
 F(\theta_{k+2}^*)
 <F(g(\theta_k^*))
 \le\frac12 F(\theta_k^*).
\]
Starting from $F(\theta_0^*)=1$ and iterating over successive
pairs of grades yields
\[
 F(\theta_{2m}^*)<2^{-m}.
\]
The highest $2m$ grades therefore contain a fraction
\[
 1-F(\theta_{2m}^*)>1-2^{-m}
\]
of the population. This proves the stated weak bound and,
in particular, implies that more than half of the students
receive one of the highest two grades and more than three
quarters receive one of the highest four.
\end{proof}

\subsection{Proof of Theorem \ref{thm:increasinghazardrate}}

\begin{proof}
The hiring-share bound
\eqref{eq:app-gpa-hiring-share} in the proof of Theorem~\ref{thm:inflationlogconcave}
uses only a nondecreasing hazard rate. Since this property
is preserved by upper truncation, the bound applies to every
remaining population with upper endpoint $b>\underline\theta$.
Consequently,
\[
 S_b(g(b))\ge e^{-1},
\]
or equivalently,
\[
 F(g(b))\le(1-e^{-1})F(b).
\]

Fix an integer $m\ge1$. If the optimal rule has fewer than
$2m$ nonempty grades, those grades contain everyone and the
result is immediate. Otherwise, combining the preceding
inequality with Lemma~\ref{lem:cutoffbounds} gives, for $k=0,2,\ldots,2m-2$,
\[
 F(\theta_{k+2}^*)
 <F(g(\theta_k^*))
 \le(1-e^{-1})F(\theta_k^*).
\]
Starting from $F(\theta_0^*)=1$ and iterating over successive
pairs of grades yields
\[
 F(\theta_{2m}^*)<(1-e^{-1})^m.
\]
Thus the share of students receiving one of the highest
$2m$ grades satisfies
\[
 1-F(\theta_{2m}^*)>1-(1-e^{-1})^m,
\]
which implies the bound stated in the theorem.
The numerical conclusions follow by taking $m=1$ and $m=2$.
\end{proof}

\end{appendices}

\bibliographystyle{econ} 
\bibliography{references}

\end{document}